\documentclass[conference,letterpaper]{IEEEtran}
\IEEEoverridecommandlockouts
\usepackage[utf8]{inputenc}
\usepackage[T1]{fontenc}
\usepackage[cmex10]{amsmath}
\usepackage{amssymb,amsfonts}
\usepackage{array,booktabs,graphicx}
\usepackage{algorithm}
\usepackage[noend]{algorithmic}
\usepackage{cite,url}
\usepackage{tikz}
\usetikzlibrary{arrows.meta}
\tikzset{
  pics/nnet/.style={code={
    \foreach \a in {-0.12,0,0.12}{\foreach \b in {-0.16,-0.053,0.053,0.16}{
      \draw[#1!40,line width=0.15pt] (-0.2,\a) -- (0,\b); \draw[#1!40,line width=0.15pt] (0,\b) -- (0.2,\a);}}
    \foreach \a in {-0.12,0,0.12}{\filldraw[fill=white,draw=#1,line width=0.25pt] (-0.2,\a) circle (0.028); \filldraw[fill=white,draw=#1,line width=0.25pt] (0.2,\a) circle (0.028);}
    \foreach \b in {-0.16,-0.053,0.053,0.16}{\filldraw[fill=white,draw=#1,line width=0.25pt] (0,\b) circle (0.028);}
    \draw[#1,rounded corners=1.5pt,line width=0.45pt] (-0.3,-0.23) rectangle (0.3,0.23);}},
  box/.style={draw,rounded corners=2pt,align=center,font=\scriptsize,inner sep=2pt,line width=0.45pt,minimum height=5.5mm},
  ar/.style={-{Stealth[length=1.25mm]},line width=0.4pt},
  lab/.style={font=\scriptsize,inner sep=1pt,align=center}}
\colorlet{cf}{blue!70!black}\colorlet{cp}{red!75!black}\colorlet{cs}{black!40}
\newtheorem{theorem}{Theorem}
\newtheorem{proposition}{Proposition}
\newtheorem{definition}{Definition}

\newtheorem{example}{Example}
\makeatletter
\def\@begintheorem#1#2{\@IEEEtmpitemindent\itemindent\relax\topsep 0pt\rmfamily\trivlist%
    \item[]\textit{\bfseries\indent #1\ #2:} \itemindent\@IEEEtmpitemindent\relax}
\def\@opargbegintheorem#1#2#3{\@IEEEtmpitemindent\itemindent\relax\topsep 0pt\rmfamily \trivlist%
    \item[]\textit{\bfseries\indent #1\ #2\ (#3):} \itemindent\@IEEEtmpitemindent\relax}
\makeatother
\newcommand{\RR}{\mathbb R}
\newcommand{\cA}{\mathcal A}
\newcommand{\cB}{\mathcal B}
\newcommand{\cH}{\mathcal H}
\newcommand{\cJ}{\mathcal J}
\newcommand{\cP}{\mathcal P}
\newcommand{\cPall}{\cP_{\mathrm{all}}}
\newcommand{\cR}{\mathcal R}
\newcommand{\cS}{\mathcal S}
\newcommand{\cI}{\mathcal I}
\newcommand{\cT}{\mathcal T}
\newcommand{\dg}{\textsuperscript{*}}
\newcommand{\tr}{\mathsf T}
\newcommand{\bB}{\mathbf B}
\newcommand{\bD}{\mathbf D}
\newcommand{\bG}{\mathbf G}
\newcommand{\bH}{\mathbf H}
\newcommand{\bI}{\mathbf I}

\newcommand{\bM}{\mathbf M}
\newcommand{\bP}{\mathbf P}
\newcommand{\bS}{\mathbf S}
\newcommand{\bU}{\mathbf U}
\newcommand{\bV}{\mathbf V}
\newcommand{\bX}{\mathbf X}
\newcommand{\bY}{\mathbf Y}
\newcommand{\bZ}{\mathbf Z}
\newcommand{\bh}{\mathbf h}

\newcommand{\bc}{\mathbf c}
\newcommand{\bx}{\mathbf x}

\newcommand{\bg}{\mathbf g}
\newcommand{\bzero}{\mathbf 0}
\newcommand{\bfeta}{\boldsymbol\eta}
\newcommand{\blambda}{\boldsymbol\lambda}
\newcommand{\bphi}{\boldsymbol\phi}
\newcommand{\bPi}{\boldsymbol\Pi}

\newcommand{\bzeta}{\boldsymbol\zeta}
\newcommand{\bv}{\mathbf v}

\newcommand{\bW}{\mathbf W}
\newcommand{\bN}{\mathbf N}

\DeclareMathOperator*{\argmin}{arg\,min}

\makeatletter
\long\def\@makecaption#1#2{%
\setbox\@tempboxa\hbox{\normalfont\footnotesize {#1.}\nobreakspace\nobreakspace #2}%
\ifx\@captype\@IEEEtablestring\else\@IEEEfigurecaptionsepspace\fi
\ifdim\wd\@tempboxa>\hsize
\setbox\@tempboxa\hbox{\normalfont\footnotesize {#1.}\nobreakspace\nobreakspace}%
\parbox[t]{\hsize}{\normalfont\footnotesize\noindent\unhbox\@tempboxa#2}%
\else
\hbox to\hsize{\normalfont\footnotesize\hfil\box\@tempboxa\hfil}%
\fi
\ifx\@captype\@IEEEtablestring\par\@IEEEtablecaptionsepspace\fi}
\makeatother
\begin{document}
\title{\fontsize{23}{27}\selectfont ReSyst: Model-Agnostic Systematic Coded Inference\\ with Generalized Reed--Solomon Decoding}
\author{Ramy~E.~Ali%
\thanks{R. E. Ali was with the University of Southern
California, Los Angeles, CA, USA, where this work
was initiated. He is now with Samsung Semiconductor,
Inc., San Diego, CA, USA (\mbox{e-mail}: ramy.ali@ieee.org).
The opinions expressed in this work are solely
those of the author and do not represent the
views of Samsung.}}
\maketitle

\begin{abstract}
Prediction serving systems must return timely, accurate predictions, although workers may straggle or return erroneous predictions from hardware faults or malicious behavior. Replication tolerates $S$ stragglers and $E$ such Byzantine workers with $S+2E+1$ copies of each of $K$ queries. Coded inference saves workers by sending query combinations, but for nonlinear models, the prediction on a combination can differ from the same combination of predictions. Two approaches address this coding mismatch. Learned parity models (ParM) approximate these combinations but must be trained per deployed model and handle only stragglers. The model-agnostic ApproxIFER encodes with Berrut's rational interpolant and fits a rational function per output, using $2(K+E)+S$ workers when $E>0$. Our main result is that Berrut codes are generalized Reed--Solomon codes at any distinct nodes: as their denominator is known, we recover the predictions of affine models exactly from $K+2E+S$ workers, $K$ fewer, with one error locator for all outputs. Our scheme, ReSyst, sends queries to systematic workers and, with at least $2K$ workers, slightly offset coded queries to parity workers to keep the coding mismatch small. We show that model-agnostic schemes with fewer workers than replication cannot make worst-case errors over Lipschitz models arbitrarily small. With 12 queries and two randomly located Gaussian faults, ReSyst with 24 workers outperforms the ApproxIFER baseline with 28 workers by 2.8--27.1 percentage points across all tasks. Accurate localization cannot compensate for a large coding mismatch: on speech with 28 workers, our locator gains 3.3 points over ApproxIFER's, whereas our encoding and reconstruction gain \mbox{28.3 points.}
\end{abstract}


\section{Introduction}\label{sec:intro}
Prediction serving systems support applications ranging from recommendation and advertising to speech and image recognition. These systems distribute queries across workers hosting the same trained model and typically must respond within tens of milliseconds~\cite{clipper,parm}. Some workers miss deadlines (stragglers), as rare slowdowns of single machines can dominate the tail latency of large services~\cite{tailatscale}. Others return erroneous predictions (Byzantine workers), as defective processors and accelerators in production fleets silently corrupt computations~\cite{cores,sdc}, or as they act maliciously~\cite{vcc}. Replication tolerates such faults and returns exact predictions, but tolerating $S$ stragglers and $E$ Byzantine workers requires $S+2E+1$ copies of each query, that is, $(S+2E+1)K$ workers for a group of $K$ queries.

Coded computing assigns each worker a combination of queries, so that a few redundant workers protect many queries; for linear and polynomial computations, it recovers exact results~\cite{lee,lcc}. Prediction models, however, are generally not polynomial, and for them this query sharing has a cost. For example, with two queries $\bX_0$ and $\bX_1$, a worker that evaluates a model $f$ at the coded query $(\bX_0+\bX_1)/2$ returns $f((\bX_0+\bX_1)/2)$, which need not equal the coded prediction $(f(\bX_0)+f(\bX_1))/2$. We call this difference the \emph{coding mismatch}. Even honest responses may contain a coding mismatch, so identifying the faulty workers does not eliminate \mbox{the coding mismatch.}

In the same example, learned parity models (ParM)~\cite{parm} send $\bX_0$ and $\bX_1$ to workers that host $f$ and their sum to a parity worker that hosts a \emph{parity model} $f_{\mathrm p}$, trained so that $f_{\mathrm p}(\bX_0+\bX_1)\approx f(\bX_0)+f(\bX_1)$. If the worker of $\bX_0$ straggles, its prediction is recovered as $f_{\mathrm p}(\bX_0+\bX_1)-f(\bX_1)$. This idea suits a single straggler best, as a parity model must be trained for each deployed model, and tolerating several stragglers takes one parity model per straggler, each trained for a different combination of predictions. Moreover, ParM does not handle Byzantine workers. Model-agnostic schemes instead use the deployed model unchanged. Some encode the queries with Berrut's rational interpolant~\cite{berrut}. Berrut approximated coded computing (BACC)~\cite{bacc} sends each worker the interpolant's value at a fixed Chebyshev point, the worker's \emph{node}, and interpolates the surviving responses. ApproxIFER~\cite{approxifer} handles Byzantine workers with $2(K+E)+S$ workers by fitting a separate rational function to each output and voting out the workers with the smallest denominator magnitudes. Both treat the Berrut code \mbox{as an approximation tool.}

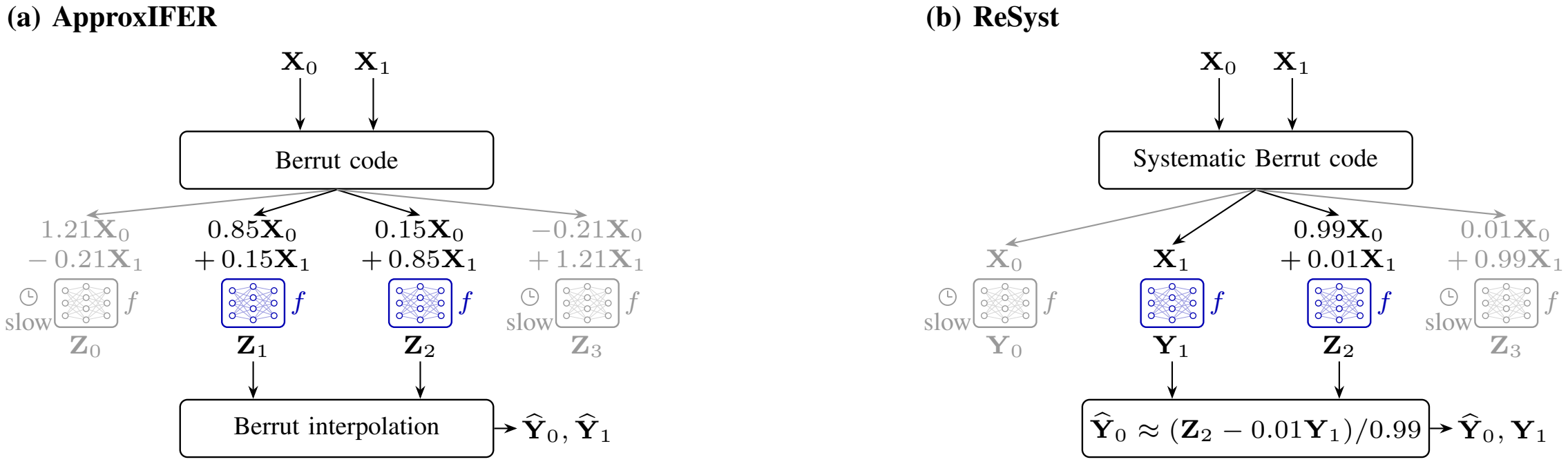
\begin{figure*}[t]
\centering
\begin{tikzpicture}[x=1cm,y=1cm]

\begin{scope}[xshift=0.00cm]
\node[lab,font=\footnotesize\bfseries,anchor=west] at (-3.2,0.00) {(a) ApproxIFER};
\node[lab] (x0) at (-0.35,-0.42) {$\bX_0$}; \node[lab] (x1) at (0.35,-0.42) {$\bX_1$};
\node[box,minimum width=30mm] (enc) at (0,-1.35) {Berrut code};
\draw[ar] (x0) -- (x0|-enc.north); \draw[ar] (x1) -- (x1|-enc.north);
\node[lab,anchor=south,text=cs] (q0) at (-2.40,-2.45) {$1.21\bX_0$\\$-\,0.21\bX_1$};
\draw[ar,cs] (enc.south) -- (q0.north);
\pic at (-2.40,-2.72) {nnet=cs};
\node[lab,text=cs,anchor=west] at (-2.09,-2.72) {$f$};
\node[lab,text=cs,anchor=north] (o0) at (-2.40,-2.99) {$\bZ_0$};
\draw[cs,line width=0.35pt] (-2.95,-2.66) circle (0.08) (-2.95,-2.66) -- ++(0,0.06) (-2.95,-2.66) -- ++(0.045,0);
\node[lab,text=cs,anchor=north] at (-2.95,-2.77) {slow};
\node[lab,anchor=south,text=black] (q1) at (-0.80,-2.45) {$0.85\bX_0$\\$+\,0.15\bX_1$};
\draw[ar,black] (enc.south) -- (q1.north);
\pic at (-0.80,-2.72) {nnet=cf};
\node[lab,text=cf,anchor=west] at (-0.49,-2.72) {$f$};
\node[lab,text=black,anchor=north] (o1) at (-0.80,-2.99) {$\bZ_1$};
\node[lab,anchor=south,text=black] (q2) at (0.80,-2.45) {$0.15\bX_0$\\$+\,0.85\bX_1$};
\draw[ar,black] (enc.south) -- (q2.north);
\pic at (0.80,-2.72) {nnet=cf};
\node[lab,text=cf,anchor=west] at (1.11,-2.72) {$f$};
\node[lab,text=black,anchor=north] (o2) at (0.80,-2.99) {$\bZ_2$};
\node[lab,anchor=south,text=cs] (q3) at (2.40,-2.45) {${-}0.21\bX_0$\\$+\,1.21\bX_1$};
\draw[ar,cs] (enc.south) -- (q3.north);
\pic at (2.40,-2.72) {nnet=cs};
\node[lab,text=cs,anchor=west] at (2.71,-2.72) {$f$};
\node[lab,text=cs,anchor=north] (o3) at (2.40,-2.99) {$\bZ_3$};
\draw[cs,line width=0.35pt] (1.85,-2.66) circle (0.08) (1.85,-2.66) -- ++(0,0.06) (1.85,-2.66) -- ++(0.045,0);
\node[lab,text=cs,anchor=north] at (1.85,-2.77) {slow};
\node[box,minimum width=30mm] (dec) at (0,-3.92) {Berrut interpolation};
\draw[ar] (o1.south) -- (o1.south|-dec.north); \draw[ar] (o2.south) -- (o2.south|-dec.north);
\draw[ar] (dec.east) -- ++(0.22,0) node[lab,anchor=west] {$\widehat{\bY}_0,\widehat{\bY}_1$};
\end{scope}
\begin{scope}[xshift=8.80cm]
\node[lab,font=\footnotesize\bfseries,anchor=west] at (-3.2,0.00) {(b) ReSyst};
\node[lab] (x0) at (-0.35,-0.42) {$\bX_0$}; \node[lab] (x1) at (0.35,-0.42) {$\bX_1$};
\node[box,minimum width=30mm] (enc) at (0,-1.35) {Systematic Berrut code};
\draw[ar] (x0) -- (x0|-enc.north); \draw[ar] (x1) -- (x1|-enc.north);
\node[lab,anchor=south,text=cs] (q0) at (-2.40,-2.45) {$\bX_0$};
\draw[ar,cs] (enc.south) -- (q0.north);
\pic at (-2.40,-2.72) {nnet=cs};
\node[lab,text=cs,anchor=west] at (-2.09,-2.72) {$f$};
\node[lab,text=cs,anchor=north] (o0) at (-2.40,-2.99) {$\bY_0$};
\draw[cs,line width=0.35pt] (-2.95,-2.66) circle (0.08) (-2.95,-2.66) -- ++(0,0.06) (-2.95,-2.66) -- ++(0.045,0);
\node[lab,text=cs,anchor=north] at (-2.95,-2.77) {slow};
\node[lab,anchor=south,text=black] (q1) at (-0.80,-2.45) {$\bX_1$};
\draw[ar,black] (enc.south) -- (q1.north);
\pic at (-0.80,-2.72) {nnet=cf};
\node[lab,text=cf,anchor=west] at (-0.49,-2.72) {$f$};
\node[lab,text=black,anchor=north] (o1) at (-0.80,-2.99) {$\bY_1$};
\node[lab,anchor=south,text=black] (q2) at (0.80,-2.45) {$0.99\bX_0$\\$+\,0.01\bX_1$};
\draw[ar,black] (enc.south) -- (q2.north);
\pic at (0.80,-2.72) {nnet=cf};
\node[lab,text=cf,anchor=west] at (1.11,-2.72) {$f$};
\node[lab,text=black,anchor=north] (o2) at (0.80,-2.99) {$\bZ_2$};
\node[lab,anchor=south,text=cs] (q3) at (2.40,-2.45) {$0.01\bX_0$\\$+\,0.99\bX_1$};
\draw[ar,cs] (enc.south) -- (q3.north);
\pic at (2.40,-2.72) {nnet=cs};
\node[lab,text=cs,anchor=west] at (2.71,-2.72) {$f$};
\node[lab,text=cs,anchor=north] (o3) at (2.40,-2.99) {$\bZ_3$};
\draw[cs,line width=0.35pt] (1.85,-2.66) circle (0.08) (1.85,-2.66) -- ++(0,0.06) (1.85,-2.66) -- ++(0.045,0);
\node[lab,text=cs,anchor=north] at (1.85,-2.77) {slow};
\node[box,minimum width=30mm] (dec) at (0,-3.92) {$\widehat{\bY}_0\approx(\bZ_2-0.01\bY_1)/0.99$};
\draw[ar] (o1.south) -- (o1.south|-dec.north); \draw[ar] (o2.south) -- (o2.south|-dec.north);
\draw[ar] (dec.east) -- ++(0.22,0) node[lab,anchor=west] {$\widehat{\bY}_0,\bY_1$};
\end{scope}
\end{tikzpicture}
\caption{ApproxIFER~\cite{approxifer} and ReSyst with $N=4$ workers for $K=2$ queries $\bX_0$ and $\bX_1$ and $S=2$ stragglers, workers 0 and~3. Workers return $\bY_j=f(\bX_j)$ or coded responses $\bZ_i$; Berrut weights are rounded to two decimals; blue: deployed model $f$; gray: stragglers. ApproxIFER spreads its nodes, so its coded queries mix $\bX_0$ and $\bX_1$. ReSyst offsets its parity nodes by a small $\delta$ from the nodes of its systematic workers, so the coding mismatch is $O(\delta)$ for a Lipschitz $f$. Here, $\delta=0.01$; ReSyst returns $\bY_1$ exactly and \mbox{decodes only $\bY_0$.}}
\label{fig:schemes}
\end{figure*}

Our central result is an algebraic identity: the Berrut code is a generalized Reed--Solomon (GRS) code. Written as a ratio of polynomials, Berrut's interpolant has a denominator $Q$ that is positive and independent of the encoded data, a classical property~\cite{berrut,floater07}, and clearing $Q$ leaves numerators that span the polynomials of \mbox{degree below~$K$.}

This identity has two consequences. First, as $Q$ is known, it need not be fitted, so one error locator can serve all outputs. Second, as the identity holds at any distinct nodes, the nodes can be chosen to control the coding mismatch. We exploit both with ReSyst (generalized \textbf{Re}ed--Solomon-based \mbox{\textbf{syst}ematic coded inference).} ReSyst sends the queries themselves to systematic workers and, with at least $2K$ workers, gives each query a parity worker whose coded query is a near-copy of it. Fig.~\ref{fig:schemes} contrasts ApproxIFER and ReSyst for two queries and two stragglers: the surviving workers of ApproxIFER evaluate mixtures of both queries, whereas ReSyst returns one prediction exactly and decodes the other from a near-copy of its query. Near-copies shrink the coding mismatch, but each query then relies on its few nearby workers, and faults at these workers can leave the query without enough reliable workers near it. This limit is not specific to ReSyst: every model-agnostic scheme with fewer workers than replication, ApproxIFER included, admits \mbox{such fault patterns.}

\subsection{Our Approach and Contributions}
Our contributions, which quantify how much near-copies shrink the coding mismatch and when faults leave a query without enough reliable workers, \mbox{are as follows:}
\begin{enumerate}
\item \textbf{GRS structure of Berrut codes.} We prove that Berrut codes are GRS codes: scaled by Berrut's denominator, the responses are evaluations of one vector polynomial of degree below $K$, up to the coding mismatch and the corruptions. For one output, the product of its polynomial and a monic error locator of degree $E$ has $K+E$ coefficients, and the locator contributes $E$ additional unknowns. By the GRS structure, the classical $K+2E+S$ workers then recover the predictions of affine models exactly, as in Lagrange coded computing (LCC)~\cite{lcc}, with one error locator for all outputs, whereas ApproxIFER fits a rational function to each output with $2(K+E)+S$ workers and \mbox{decodes by interpolation.}
\item \textbf{Mismatch-aware systematic encoding.} ReSyst sends the queries to systematic workers, whose honest responses are exact. Affine models need only $K+2E+S$ workers; for nonlinear models, ReSyst also limits the coding mismatch by placing a parity node at a small offset $\delta$ from each systematic node, which takes at least $2K$ workers. If the accepted responses are honest and every query keeps its systematic worker or a nearby parity worker, the predictions of a Lipschitz model are reconstructed with error $O(\delta)$, the minimax order for this placement when the queries are affinely independent. Below $K(S+2E+1)$ workers, every model-agnostic scheme admits fault patterns under which two Lipschitz models with different predictions produce identical received responses. With one straggler and no Byzantine workers, ReSyst attains the resulting optimal threshold of $2K$ workers for Lipschitz models. Systematic layouts are standard~\cite{parm,lee}, and successive approximation coding clusters evaluation points near interpolation points for matrix multiplication~\cite{sac}; our offsets instead target the coding mismatch of \mbox{nonlinear models.}
\item \textbf{Joint algebraic error location.} Our proposed decoder builds two candidate sets of workers to reject, one with an algebraic error locator shared by all outputs and one by greedy selection. It refines each by a bounded number of single-worker exchanges, each decreasing a syndrome residual, and keeps the refined set with the smaller residual. It always rejects $E$ responses. For affine models and $K+2E+S$ workers, in exact arithmetic, these include every Byzantine response, and it recovers the predictions exactly. For nonlinear models, the coding mismatch can make it keep Byzantine responses, so we evaluate its localization empirically. For fixed $E$, $S$, and number of exchanges, after a setup per set of responders, it uses $O(CK^2)$ operations per group of $K$ queries with $C$ outputs, versus $O(CK^3)$ for \mbox{ApproxIFER's per-output fits.}
\item \textbf{Mismatch before localization.} With 12 queries and two randomly located Gaussian faults, ReSyst with 24 workers outperforms our ApproxIFER baseline with 28 workers by 2.8--27.1 percentage points on six image, speech, and text tasks. When each scheme has $2(K+E)$ workers and its $E$ workers nearest to a query are Byzantine, ReSyst is more accurate than this baseline in all 18 tested settings, by 0.1--12.1 points. Accurate localization cannot compensate for a large coding mismatch: on speech with 28 workers, our locator gains 3.3 points over ApproxIFER's, whereas our encoding and reconstruction gain 28.3 points. Averaged over all 378 Byzantine pairs among 28 workers, ReSyst improves accuracy over the baseline by 3.4--13.7 points across four image tasks. For the eight pairs that eliminate a query's entire cluster of nearby workers, however, accuracy on that query falls near chance even with \mbox{perfect fault localization.}
\end{enumerate}

\textbf{Organization.} Section~\ref{sec:model} formulates the problem, Section~\ref{sec:berrut} shows that Berrut codes are GRS codes, Sections~\ref{sec:enc} and~\ref{sec:dec} present ReSyst's encoder and decoder, Section~\ref{sec:exp} reports the experiments, Section~\ref{sec:conc} concludes, and the \mbox{appendices contain the proofs.}

\subsection{Related Work}
We now discuss the closely related works.

\textbf{Coded computation and Byzantine resilience.} Coded computing protects linear computations, such as matrix multiplication, against stragglers~\cite{lee}. LCC~\cite{lcc} extends it to polynomials and, through Reed--Solomon decoding, tolerates stragglers and Byzantine workers. List-decodable coded computing~\cite{listdecode} can tolerate more Byzantine workers than LCC: its list decoder returns candidate results, and side information that the master computes cheaply selects the true one. Verifiable coded computing~\cite{vcc} decouples Byzantine workers from stragglers: it verifies each returned result, detecting corruption with high probability, and treats a result that fails like a missing one, so each Byzantine worker costs one additional worker, whereas LCC needs two additional workers per \mbox{Byzantine worker.} In distributed training, workers can compute redundant gradients~\cite{draco}, which let the parameter server eliminate Byzantine updates and train the same model as without them. Analog LCC~\cite{analoglcc} extends LCC to the reals, where robust analog LCC~\cite{alcc} locates Byzantine workers by discrete Fourier transform syndromes and numerical stability matters~\cite{ramamoorthy22}. These works target exact recovery, mostly of polynomials, which neural \mbox{networks are not.}

\textbf{Approximate coded inference.} Learned schemes train parity models~\cite{parm}, encoders and decoders~\cite{learncode}, or invertible feature extractors~\cite{codedinvnet}. Without training, nested regression coded computing (NeRCC)~\cite{nercc} handles stragglers, learning-theoretic coded computing bounds the recovery error for Lipschitz models with bounded second derivatives~\cite[Thm.~3]{gcc}, and general coded computing (GCC) orders the queries along the data manifold~\cite{manifoldgcc} and, in its adversarial version, bounds the influence of corruptions~\cite{gcc_adv,gcc_adv2}. Group testing~\cite{gpbacc} and discrete cosine transform (DCT) syndromes~\cite{sbacc,rbacc} also locate faulty workers in Berrut codes; robust BACC~\cite{rbacc} relates Berrut codes to DCT codes through a Taylor expansion at first-kind Chebyshev nodes. That relation is approximate and node-specific; the GRS structure is exact at any \mbox{distinct nodes.}

\textbf{Nearby evaluation points.} Layer-wise successive approximation coding~\cite{sac} clusters the evaluation points of the workers near the interpolation points to approximate matrix products progressively with stragglers, and clustered nodes govern the conditioning of Vandermonde matrices~\cite{batenkov2020,batenkov2021}. Unlike these works, we place parity nodes near the systematic nodes of a Berrut code to control the coding mismatch of nonlinear models with unknown \mbox{faulty workers.}

\section{System Model and Preliminaries}\label{sec:model}
In this section, we formulate coded inference with stragglers and Byzantine workers (Section~\ref{sec:problem}) and recall \mbox{Berrut codes (Section~\ref{sec:prelim}).}

\textbf{Notation.} Matrices and vectors are in bold. Let $[n]=\{0,\ldots,n-1\}$. For a matrix $\bM$, $\bM_{\cP}$ consists of its columns in $\cP$, and $\bM_{\cJ,\cP}$ consists of the entries of $\bM_{\cP}$ in the rows in $\cJ$. Vectors are columns, except codewords, which are rows. For vectors, $\|\cdot\|$ denotes the Euclidean norm; $\|\cdot\|_F$ and $\langle\cdot,\cdot\rangle_F$ denote the Frobenius norm and inner product; $\bM^\dagger$, $\|\bM\|_2$, and $\sigma_{\min}(\bM)$ denote the pseudoinverse, spectral norm, and smallest singular value \mbox{of $\bM$.}

\subsection{Problem Formulation}\label{sec:problem}
\textbf{Coded inference.} A master serves a prediction model $f:\RR^{d_0}\to\RR^C$, which maps a query of dimension $d_0$ to $C$ logits~\cite{approxifer}, with $N$ workers; worker $i\in[N]$ hosts a model $f_i:\RR^{d_0}\to\RR^C$. The master serves the incoming queries in \emph{groups} of $K\ge2$ and encodes and decodes each group separately. For a group of queries $\bX_0,\ldots,\bX_{K-1}$, it seeks their predictions $\bY_j=f(\bX_j)$, $j\in[K]$. Let $\bX=[\bX_0,\ldots,\bX_{K-1}]\in\RR^{d_0\times K}$ and $\bY=[\bY_0,\ldots,\bY_{K-1}]\in\RR^{C\times K}$. A \emph{coded scheme} consists of a generator matrix $\bG\in\RR^{K\times N}$ and a decoder; its \emph{code} is the row space of $\bG$, whose elements are \emph{codewords}. The master encodes the queries as
\begin{equation}\label{eq:enc}
\widetilde{\bX}=\bX\bG,\qquad\widetilde{\bX}_i=\textstyle\sum_{j\in[K]}G_{ji}\bX_j,\quad i\in[N],
\end{equation}
and sends column $i$, the \emph{coded query} $\widetilde{\bX}_i$, to worker $i$. Let $\cPall=\{K,\ldots,N-1\}$ be the last $N-K$ workers. The scheme is \emph{systematic} if ${\bG=[\bI_K\mid\bG_{\cPall}]}$, so that ${\widetilde{\bX}=[\bX\mid\bX\bG_{\cPall}]}$: the first $K$ workers, the \emph{systematic workers}, evaluate the original queries, and those in $\cPall$, the \emph{parity workers}, evaluate the parity \mbox{queries $\bX\bG_{\cPall}$.}

\begin{definition}[Model-agnostic scheme]\label{def:ma}
A scheme is \emph{model-agnostic} if its generator matrix does not depend on $f$, $f_i=f$ for every worker $i$, and its decoder uses $f$ \mbox{only through the responses.}
\end{definition}
ParM~\cite{parm} is not model-agnostic, as its parity workers host trained parity models. ApproxIFER and ReSyst are model-agnostic, and we consider only such schemes, so worker $i$ evaluates $f$ at its query. Our decoder uses only the responses \mbox{for the group it decodes.}

\textbf{Threat model.} We consider two types of faulty workers. At most $S$ workers are \emph{stragglers}: they fail to return finite responses in time, so the master knows which responses are missing. At most $E$ workers are \emph{Byzantine}: they return erroneous responses, due to hardware faults or malicious behavior. Each responding worker $i$ returns $\bZ_i=f(\widetilde {\bX}_i)+\bB_i$, where the \emph{corruption} $\bB_i$ is nonzero exactly if worker $i$ is Byzantine. We place no further restriction on these faults: in the worst case, an adversary who knows the queries, the model, the code, and the decoder chooses which workers straggle, which are Byzantine, and how the Byzantine workers jointly respond. Our exactness results for affine models and our lower bound on the number of workers hold against this adversary; over Lipschitz models, no scheme can guarantee a small worst-case error with fewer workers than replication, so Section~\ref{sec:res-gate} also measures every pair of Byzantine workers and two targeted attacks. The master is trusted. It knows the bounds $S$ and $E$, but neither the number nor the locations of the Byzantine workers. The privacy of the queries is outside our scope, as systematic workers receive \mbox{the original queries.}

\textbf{Response model.} With the \emph{coding mismatch}
\begin{equation}\label{eq:mis}
\bfeta_i=f(\widetilde {\bX}_i)-\textstyle\sum_{j\in[K]}G_{ji}\bY_j,\quad i\in[N],
\end{equation}
the responses of the set $\cA$ of the $m\ge N-S$ \mbox{responders then satisfy}
\begin{equation}\label{eq:resp}
\begin{aligned}
\bZ_{\cA}&=f(\widetilde {\bX}_{\cA})+\bB_{\cA}\\
&=\underbrace{\bY\bG_{\cA}}_{\text{codewords}}+\underbrace{\bfeta_{\cA}}_{\text{coding mismatch}}+\underbrace{\bB_{\cA}}_{\text{Byzantine corruption}},
\end{aligned}
\end{equation}
where $\bZ,\bfeta,\bB\in\RR^{C\times N}$ have the columns $\bZ_i$, $\bfeta_i$, and $\bB_i$, $f(\widetilde {\bX}_{\cA})$ has the columns $f(\widetilde {\bX}_i)$, $i\in\cA$, and each row of $\bY$ is a message whose codeword, restricted to the responders, is the corresponding row \mbox{of $\bY\bG_{\cA}$.} The coding mismatch vanishes at the systematic workers and for every linear $f$. The master knows $\bG$ and the queries but cannot evaluate $f$ or observe the set $\cB\subseteq\cA$ of Byzantine responders; it \emph{localizes} a set $\cT\subseteq\cA$, rejects those responses, and estimates $\bY$ from the others. We assume $N-S\geq K$ for $E=0$, as fewer than $K$ responses do not determine a codeword, and $N-S\geq K+E+1$ for $E\geq 1$, so that after $E$ rejections, a response beyond $K$ remains to check the fit: Section~\ref{sec:berrut} shows that some $\bY'$ fits any $K$ responses exactly, whatever \mbox{the faults.}

\subsection{Berrut Codes}\label{sec:prelim}
For $j\in[K]$, let the \emph{query nodes} be $\alpha_j=\cos\theta_j$, with $\theta_j=(2j+1)\pi/(2K)$. Berrut's rational interpolant~\cite{berrut}, used in~\cite{bacc,approxifer},
\begin{equation}\label{eq:berrut}
\widetilde{\bX}(z)=\sum_{j\in[K]}\ell_j(z)\bX_j,\quad
\ell_j(z)=\frac{(-1)^j/(z-\alpha_j)}{\sum_{a\in[K]}(-1)^a/(z-\alpha_a)},
\end{equation}
passes through each query at its node. At $z=\alpha_k$, $k\in[K]$, \eqref{eq:berrut} divides by zero, so we set $\ell_j(\alpha_k)$ to the limit of $\ell_j(z)$ as $z\to\alpha_k$. Multiplying the numerator and the denominator of $\ell_j(z)$ by $z-\alpha_k$ shows that this limit is $1$ if $j=k$ and $0$ otherwise, so $\widetilde{\bX}(\alpha_k)=\bX_k$. The weights $\ell_j(z)$ sum to one, and the interpolant has no real poles~\cite{berrut}. Worker $i\in[N]$ has a distinct real \emph{node} $t_i$ and receives the value of the interpolant there; the \emph{Berrut code} is
\begin{equation}\label{eq:bcode}
G_{ji}=\ell_j(t_i),\quad\text{i.e.,}\quad\widetilde{\bX}_i=\widetilde{\bX}(t_i),\qquad j\in[K],\ i\in[N],
\end{equation}
so $\widetilde{\bX}_i=\bX_j$ if $t_i=\alpha_j$, and $\widetilde{\bX}_i$ is a combination of queries otherwise. The subscript of $\widetilde{\bX}_i$ indexes a worker, not a query: $\widetilde{\bX}_i=\bX_i$ holds when $t_i=\alpha_i$, as for the systematic workers of ReSyst (Section~\ref{sec:nodes}), but not in general. The columns of $\bG$ sum to one, so the coding mismatch vanishes for every affine $f$. BACC~\cite{bacc} uses $t_i=\cos(i\pi/(N-1))$, $i\in[N]$, and decodes by Berrut's interpolant of the surviving responses, alternating the signs of the weights over the ordered survivors. Our ApproxIFER baseline (App.) uses this decoder after ApproxIFER's locator, the nodes $t_i=\cos(i\pi/N)$, and $N=K+S$ \mbox{workers if $E=0$.}\footnote{ApproxIFER~\cite{approxifer} uses BACC's nodes and weights each surviving response by the sign of its original index. With one straggler and BACC's nodes, the accuracy of our implementation is 24.5--28.4 points below that reported in~\cite{approxifer} for its five CIFAR-10 networks; with the nodes $\cos(i\pi/N)$, the two differ by less than one point, so App.\ uses these nodes. App.\ alternates the signs over the ordered survivors, as BACC does, because the signs of the original indices can repeat across consecutive survivors, and the denominator can then vanish between them (e.g., $1/(z+1)+1/(z-1)$ at $z=0$). Section~\ref{sec:setup} compares \mbox{the two designs.}}

\section{The GRS Structure of Berrut Codes}\label{sec:berrut}
In this section, we show that Berrut codes are GRS codes and that, as a result, $K+2E+S$ workers decode affine models exactly, a threshold that is tight for \mbox{affinely independent queries.}

Berrut's denominator is independent of the data~\cite{berrut,bacc}. Multiplying each numerator and denominator in~\eqref{eq:berrut} by $\omega(z)=\prod_{j\in[K]}(z-\alpha_j)$ gives polynomials with a common denominator. Recall that, for distinct nodes $t_i$ and nonzero multipliers $v_i$, the GRS code of dimension $K$ is
\begin{equation*}
\{(v_iP(t_i))_{i\in[N]}:\deg P<K\}.
\end{equation*}
It is maximum distance separable (MDS), as a nonzero polynomial of degree below $K$ has fewer \mbox{than $K$ roots.}

\begin{theorem}[GRS structure and exact affine decoding]\label{thm:grs}
Let $P_j(z)=(-1)^j\omega(z)/(z-\alpha_j)$, $j\in[K]$, and $Q=\sum_{j\in[K]}P_j$. \mbox{Then $Q>0$ on $\RR$ and}
\begin{equation}\label{eq:gpq}
G_{ji}=\frac{P_j(t_i)}{Q(t_i)},\qquad j\in[K],\ i\in[N].
\end{equation}
Consequently, for every set $\cA$ of $m\ge K$ workers, the rows of $\bG_{\cA}$ span the GRS code of dimension $K$ with nodes $t_i$ and multipliers $1/Q(t_i)$, and any $K$ columns of $\bG$ are linearly independent: the row space of $\bG$ is an MDS code with minimum distance $N-K+1$. In particular, \mbox{the responses~\eqref{eq:resp} satisfy}
\begin{equation}\label{eq:grsresp}
Q(t_i)\bZ_i=\bP(t_i)+Q(t_i)\bfeta_i+Q(t_i)\bB_i,\qquad i\in\cA,
\end{equation}
where $\bP=\sum_{j\in[K]}\bY_jP_j$ is a vector polynomial of degree below~$K$. If $f$ is affine and $N\ge K+2E+S$, then, for at most $S$ stragglers and $E$ Byzantine workers with any corruptions, the responses determine $\bY$, and one linear system shared by all outputs recovers it in \mbox{polynomial time.}
\end{theorem}
Appendix~\ref{app:grs} proves the theorem. The master knows each $Q(t_i)$ before any response arrives, as $Q$ depends only on the nodes. Multiplying an honest response by $Q(t_i)$ thus turns it into the evaluation $\bP(t_i)$ of a polynomial whenever the coding mismatch vanishes, as it does \mbox{for affine models.}
\begin{example}[Two queries]\label{ex:k2}
For $K=2$, the query nodes are $\alpha_0=-\alpha_1=1/\sqrt2$, so $P_0(z)=z+1/\sqrt2$, $P_1(z)=1/\sqrt2-z$, and $Q=\sqrt2$ is constant. The interpolant $\widetilde{\bX}(z)=(\bX_0+\bX_1)/2+z(\bX_0-\bX_1)/\sqrt2$ is affine in $z$, and a worker with node $t=0$ receives $(\bX_0+\bX_1)/2$, the coded query of the example in \mbox{Section~\ref{sec:intro}.}
\end{example}
\begin{example}[Three queries]\label{ex:k3}
For $K=3$, the query nodes are $\alpha_0=-\alpha_2=\sqrt3/2$ and $\alpha_1=0$, so $P_0(z)=z(z+\sqrt3/2)$, $P_1(z)=3/4-z^2$, $P_2(z)=z(z-\sqrt3/2)$, and $Q(z)=z^2+3/4$. Thus $Q(t)\widetilde{\bX}(t)=\sum_{j\in[K]}P_j(t)\bX_j$ is a vector polynomial of degree at most \mbox{two in $t$.}
\end{example}

In~\eqref{eq:grsresp}, clearing $Q$ removes it from the code but not from the inputs: workers evaluate $f$ at $Q$-dependent points, and the coding mismatch remains, \mbox{scaled by $Q(t_i)$.}

\textbf{Decoding with a known denominator.} ApproxIFER locates faulty workers by fitting each output with a ratio $\widetilde P/\widetilde Q$ of two unknown polynomials of degree less than $K+E$, using $N=2(K+E)+S$ workers, and then interpolates the remaining responses; this interpolation is inexact in general, even for affine models (Section~\ref{sec:nodes}). With $Q$ known,~\eqref{eq:grsresp} can be decoded as in Berlekamp--Welch decoding~\cite{welch86}, with a \emph{locator}: a polynomial of degree at most $E$ that vanishes at the nodes of the faulty workers. For one output, a monic locator of degree $E$, with extra roots if fewer workers are faulty, has $E$ free coefficients and its product with $\bP$ has $K+E$ coefficients, giving $K+2E$ unknowns. Indeed, by Theorem~\ref{thm:grs}, $N=K+2E+S$ workers suffice for affine models, with one locator for \mbox{all outputs.}

\textbf{Optimality.} For affinely independent queries (hence $K\le d_0+1$), the threshold $K+2E+S$ of Theorem~\ref{thm:grs} cannot be lowered: affine models can attain every $\bY$, so exact recovery meets the classical MDS error-and-erasure limit~\cite{macwilliams,lcc}: with fewer than $K+2E+S$ workers, two codewords at distance $N-K+1$ cannot be distinguished when $S$ erasures and two sets of at most $E$ errors cover their differences. For nonlinear models, the coding mismatch moves honest responses off the code, so the MDS property alone does not give exact recovery; Section~\ref{sec:enc} designs the nodes \mbox{to control it.}

\section{Mismatch-Aware Systematic Encoding}\label{sec:enc}
In this section, we describe how ReSyst encodes the queries and reconstructs the predictions. For each group of $K$ queries, the master sends the queries to the systematic workers and coded queries to the parity workers. If $N<2K$, the parity nodes are interlaced with the queries; if $2K\le N\le4K$, at least one parity node is near each query, which reduces the coding mismatch (Section~\ref{sec:nodes}). After the decoder of Section~\ref{sec:dec} rejects $E$ responses, the master keeps the accepted systematic predictions and reconstructs the others from the accepted parity responses; Section~\ref{sec:rec} bounds the reconstruction error when the accepted responses are honest and gives the number of workers that any scheme needs for an arbitrarily small worst-case error \mbox{over Lipschitz models.}

\subsection{Parity-Node Placement}\label{sec:nodes}
Localization cannot remove the coding mismatch. If the decoder rejects exactly the Byzantine responders, the others, in $\cH=\cA\setminus\cB$, return $\bZ_{\cH}=\bY\bG_{\cH}+\bfeta_{\cH}$. The decoder of BACC and App., Berrut's interpolant of these responses evaluated at the $\alpha_j$, is a linear map $\bD_{\cH}$, whereas the least-squares estimate $\bZ_{\cH}\bG_{\cH}^\dagger$ is consistent with the code; their errors are
\begin{align*}
\bZ_{\cH}\bD_{\cH}-\bY&=\bY(\bG_{\cH}\bD_{\cH}-\bI_K)+\bfeta_{\cH}\bD_{\cH},\\
\bZ_{\cH}\bG_{\cH}^\dagger-\bY&=\bfeta_{\cH}\bG_{\cH}^\dagger.
\end{align*}
In general, $\bG_{\cH}\bD_{\cH}\neq \bI_K$, so this decoder is inexact even for affine models, for which $\bfeta_{\cH}=\bzero$. Least squares removes this inconsistency but can amplify the coding mismatch; we next bound the coding mismatch and place the parity nodes to reduce \mbox{this bound.}

\textbf{Systematic nodes.} Choosing $t_i=\alpha_i$, $i\in[K]$, makes the code systematic, $\bG=[\bI_K\mid\bG_{\cPall}]$: honest systematic workers return exact predictions. The $n_{\mathrm p}=N-K$ parity nodes determine $\bG_{\cPall}$ and hence the reconstruction quality. For $L$-Lipschitz $f$, $\|f(\bx)-f(\bx')\|\le L\|\bx-\bx'\|$ for all inputs; neither the encoder nor the decoder needs $L$. As the columns of $\bG$ sum to one, $\widetilde {\bX}_i-\bX_j=\sum_{k\in[K]\setminus\{j\}}G_{ki}(\bX_k-\bX_j)$ and $\bfeta_i=f(\widetilde {\bX}_i)-f(\bX_j)-\sum_{k\in[K]\setminus\{j\}}G_{ki}(\bY_k-\bY_j)$ for every $i\in[N]$ and $j\in[K]$. The triangle inequality then gives
\begin{equation}\label{eq:eta}
\|\bfeta_i\|\le2L\textstyle\sum_{k\in[K]\setminus\{j\}}|G_{ki}|\,\|\bX_k-\bX_j\|.
\end{equation}
Thus smaller weights $|G_{ki}|$, $k\in[K]\setminus\{j\}$, reduce \mbox{this bound.}

\begin{figure}[t]
\centering
\includegraphics[width=\columnwidth]{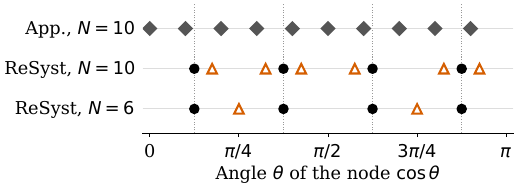}
\caption{Worker nodes for $K=4$ queries: App.'s nodes (diamonds) for $N=10$, and ReSyst's systematic nodes (circles) at the query angles (dotted) with parity nodes (triangles), nearby for $N=10$ and interlaced for $N=6$. Only the nearby nodes depend on the offset $\delta$; here $\delta=0.2$ for visibility, and the experiments \mbox{use $\delta=0.01$.}}
\label{fig:nodes}
\end{figure}

\textbf{Nearby parity nodes.} We place the parity nodes in the angular domain when $K\le n_{\mathrm p}\le3K$. Let $h=\pi/K$, let $\delta>0$ be a small offset, and let $s_j=1$ for $\theta_j<\pi/2$ and $s_j=-1$ otherwise. The first $K$ parity nodes give each query a nearby worker. We use the remaining nodes to form symmetric pairs, which cancel first-order error under Theorem~\ref{thm:rec}(iii), and to give more queries an additional \mbox{nearby worker.} Define $\cI^n_k=\{\lfloor(i+1/2)n/k\rfloor:i\in[k]\}$ for $1\le k\le n$, with $\cI^n_0=\varnothing$, and let $n_{\mathrm s}=\min(n_{\mathrm p}-K,K)$ and $n_{\mathrm r}=n_{\mathrm p}-K-n_{\mathrm s}\le K$. The parity nodes are, in three \mbox{consecutive sets,}
\begin{equation}\label{eq:nodes}
\begin{aligned}
&\cos(\theta_j+s_j\delta h),&&j\in[K],\\
&\cos(\theta_l-s_l\delta h),&&l\in\cI^K_{n_{\mathrm s}},\\
&\cos(\theta_l+2s_l\delta h),&&l\in\cI^K_{n_{\mathrm r}}.
\end{aligned}
\end{equation}
The second set forms symmetric pairs with the first, and the signs direct the first and third sets of offsets toward $\pi/2$, except at $\pi/2$ itself. The nodes are distinct for $0<\delta<1/4$, or $0<\delta<1/2$ if $n_{\mathrm p}\le2K$: the parity nodes of adjacent queries move toward each other by at most $4\delta h$ or $2\delta h$ in angle, respectively, while adjacent queries are $h$ apart. We use $\delta=0.01$. The offset must be positive: with $\delta=0$, every parity node would coincide with a systematic node, and ReSyst would reduce to replication, which needs $S+2E+1$ copies of each query. As $\delta\to0$, each nearby parity worker approaches a copy of its systematic worker, so a fault at one becomes hard to tell from a fault at the other; Section~\ref{sec:setup} checks offsets \mbox{from $10^{-4}$ to $0.2$.} We say that $\cos(\theta_j+c\,\delta h)$, $c\in\{s_j,-s_j,2s_j\}$, is associated with query $j$ \mbox{and has coefficient $c$.}

\textbf{Clusters.} For $j\in[K]$, the \emph{cluster} of query $j$ consists of systematic worker $j$ and the parity workers associated with query $j$. By Theorem~\ref{thm:grs}, the code is MDS for every positive offset that keeps the \mbox{nodes distinct.}

\textbf{Interlaced nodes.} When $n_{\mathrm p}<K$, we instead use interlaced parity nodes (Fig.~\ref{fig:nodes}), at angles $l\pi/K$, $l\in\cI^{K+1}_{n_{\mathrm p}}$. Only for comparison with nearby nodes at the same $n_{\mathrm p}\ge K$ (Section~\ref{sec:rec}), interlaced nodes use the same rule if $n_{\mathrm p}\le K+1$; otherwise we use all $K+1$ angles $l\pi/K$ and the angles $(2l+1)\pi/(4K)$, $l\in\cI^{2K}_{n_{\mathrm p}-K-1}$. We do not \mbox{consider $n_{\mathrm p}>3K$.}

\subsection{Reconstruction from Honest Responses}\label{sec:rec}
Given the rejected set $\cT\subseteq\cA$ of at most $E$ responders (Section~\ref{sec:dec}; $\cT=\varnothing$ if $E=0$), the master returns the responses $\bZ_{\cJ_0}$ of the systematic responders $\cJ_0$ outside $\cT$ and reconstructs the \emph{missing} predictions $\bY_{\cJ_1}$, $\cJ_1=[K]\setminus\cJ_0$, from the parity responders $\cP\subseteq\cPall$ outside $\cT$. Subtracting the contribution of the accepted systematic predictions from the parity responses leaves a least-squares problem \mbox{in the missing predictions alone:}
\begin{equation}\label{eq:ls}
\widehat {\bY}_{\cJ_1}=\argmin_{\bY'}\|\bZ_{\cP}-\bZ_{\cJ_0}\bG_{\cJ_0,\cP}-\bY'\bG_{\cJ_1,\cP}\|_F.
\end{equation}
Thus reconstruction never modifies an accepted systematic response. The solution is unique by Theorem~\ref{thm:grs}, since the nodes of $\cJ_0\cup\cP$ are distinct and $|\cJ_0|+|\cP|\ge m-E\ge K$. For honest accepted responses, by~\eqref{eq:resp},
\begin{equation}\label{eq:reduced}
\bZ_{\cP}-\bZ_{\cJ_0}\bG_{\cJ_0,\cP}=\bY_{\cJ_1}\bM+\bfeta_{\cP},\qquad\bM=\bG_{\cJ_1,\cP},
\end{equation}
where $\bM$ has full row rank, as a codeword that vanishes at the at least $K$ workers of $\cJ_0\cup\cP$ is zero; hence
\begin{equation}\label{eq:recerr}
\widehat {\bY}_{\cJ_1}-\bY_{\cJ_1}=\underbrace{\bfeta_{\cP}}_{\text{coding mismatch}}\,
\underbrace{\bM^\dagger}_{\text{amplification}},
\end{equation}
so the error is at most $\|\bM^\dagger\|_2\|\bfeta_{\cP}\|_F$. Let $\cP_j\subseteq\cP$ denote the accepted parity workers associated with query $j$. Closeness acts on both factors. The coding mismatch is $O(\delta)$: a parity worker $i$ associated with query $j$ has the node $t_i=\alpha_j+O(\delta)$, and each $\ell_k$, $k\in[K]\setminus\{j\}$, is smooth and vanishes at $\alpha_j$, so $G_{ki}=\ell_k(t_i)=O(\delta)$ and, by~\eqref{eq:eta}, $\|\bfeta_i\|=O(\delta)$. The amplification stays bounded under \emph{coverage}, that is, if every missing prediction keeps such a worker ($\cP_j\neq\varnothing$ for every $j\in\cJ_1$): as $\delta\to0$, $\bM$ tends to the matrix $\bM_0$ with $(\bM_0)_{ji}=1$ if $i\in\cP_j$ and $0$ otherwise, whose rows have disjoint nonempty supports, so $\sigma_{\min}(\bM_0)\ge1$ and, by continuity, $\|\bM^\dagger\|_2\le2$ for small $\delta$. Without coverage, a row of $\bM$ is $O(\delta)$, so $\|\bM^\dagger\|_2$ grows at least as $1/\delta$, although~\eqref{eq:ls} still has a unique solution. With $K=12$, $N=28$, and $\delta=0.01$, losing two responses leaves a missing prediction in 258 of the 378 pairs; $\|\bM^\dagger\|_2\le1.01$ in the 250 that keep coverage and reaches 53.4 in the 8 that do not. Symmetric pairs can improve the \mbox{rate further.}

Theorem~\ref{thm:rec} bounds the reconstruction error of~\eqref{eq:ls} for Lipschitz models. Under coverage, this error is $O(\delta)$, an order that is minimax optimal over Lipschitz models for affinely independent queries. The theorem also gives conditions under which symmetric pairs make the error $O(\delta^2)$ for models with a Lipschitz Jacobian. It assumes the nearby placement of Section~\ref{sec:nodes} with $\delta>0$ such that the nodes are distinct, fixed sets $\cJ_0$ and $\cP$ with $|\cJ_0|+|\cP|\ge K$, and $\cJ_1\neq\varnothing$. Let $\Delta_{\max}=\max_{j,k\in[K]}\|\bX_j-\bX_k\|$, let $\mu_i=\sum_{k\in[K]\setminus\{j_i\}}|G_{ki}|$ for each worker $i\in[N]$, associated with query $j_i$, and let $\cR$ be the set of the coded queries of the accepted workers. The \emph{minimax error} is the infimum, over decoders operating on the accepted responses, of the supremum of $\|\widehat {\bY}_{\cJ_1}-\bY_{\cJ_1}\|_F$ over \mbox{$L$-Lipschitz $f$.}

\begin{theorem}[Reconstruction accuracy]\label{thm:rec}
Let the accepted responses be honest. (i) If $f$ is $L$-Lipschitz, \mbox{the reconstruction error satisfies}
\begin{equation*}
\|\widehat {\bY}_{\cJ_1}-\bY_{\cJ_1}\|_F\le\frac{2L\Delta_{\max}}{\sigma_{\min}(\bG_{\cJ_1,\cP})}
\Big(\sum_{i\in\cP}\mu_i^2\Big)^{1/2}.
\end{equation*}
Under coverage, this bound is at most $\kappa L\delta$ for small $\delta$.\\
(ii) The minimax error is $L(\sum_{j\in\cJ_1}\mathrm{dist}(\bX_j,\cR)^2)^{1/2}$, attained by returning, for each $j\in\cJ_1$, the response at a nearest coded query in $\cR$. For affinely independent queries, it is at least $\kappa'L\delta$ for small $\delta$ under coverage, and at least $\kappa''L$ if the $n_{\mathrm p}$ parity nodes are interlaced instead, with the same accepted sets.\\
(iii) Under coverage, if the Jacobian $Df$ of $f$ is Lipschitz near the queries and the accepted parity nodes of $j\in\cJ_1$ are exactly the symmetric pair $\cos(\theta_j\pm s_j\delta h)$, then $\|\widehat {\bY}_j-\bY_j\|=O(\delta^2)$, with an $f$-dependent constant.\\
The constants $\kappa,\kappa',\kappa''>0$ may depend on the queries and accepted sets, but not on $f$ or $\delta$.
\end{theorem}
Appendix~\ref{app:rec} proves the theorem. Without coverage, the minimax error does not vanish: if a missing query $\bX_j$ has lost its whole cluster, every accepted coded query tends to another query as $\delta\to0$, since $G_{ki}=O(\delta)$ for $k\in[K]\setminus\{j_i\}$, so~(ii) gives, for distinct queries,
\begin{equation}\label{eq:lost}
\liminf_{\delta\to0}\,\inf_D\sup_f\|\widehat{\bY}_{\cJ_1}-\bY_{\cJ_1}\|_F\ge Ld_{\min},
\end{equation}
where $d_{\min}=\min_{k,l\in[K],\,k\neq l}\|\bX_k-\bX_l\|$, $D$ ranges over decoders of the accepted responses, and $f$ over $L$-Lipschitz models: even an optimal decoder in exact arithmetic has a worst-case error that does not vanish as $\delta\to0$. 

\textbf{Averaging and cancellation.} The least squares~\eqref{eq:ls} averages the coding mismatches of nearby workers, and symmetric pairs cancel their first-order terms. For honest accepted responses, \eqref{eq:reduced} turns the normal equations of~\eqref{eq:ls} into
\begin{equation}\label{eq:normal}
(\widehat{\bY}_{\cJ_1}-\bY_{\cJ_1})\bM\bM^{\tr}=\bfeta_{\cP}\bM^{\tr}.
\end{equation}
Under coverage, both the reconstruction error and the coding mismatch are $O(\delta)$. Since $\bM-\bM_0=O(\delta)$, replacing $\bM$ by $\bM_0$ in~\eqref{eq:normal} changes both sides by only $O(\delta^2)$. As $\bM_0\bM_0^{\tr}$ is diagonal with the entries $|\cP_j|$ and column $j$ of $\bfeta_{\cP}\bM_0^{\tr}$ is $\sum_{i\in\cP_j}\bfeta_i$, this gives, for $j\in\cJ_1$,
\begin{equation}\label{eq:avg}
\widehat{\bY}_j-\bY_j=\frac{1}{|\cP_j|}\sum_{i\in\cP_j}\bfeta_i+O(\delta^2):
\end{equation}
the least squares averages the coding mismatches of the accepted parity workers of query $j$, and it attains the minimax order of~(ii) for affinely independent queries. The coded query of such a worker $i$ is $\bX_j+\beta_i\delta\bv_j+O(\delta^2)$, where $\beta_i$ is proportional to the coefficient of $i$ and $\bv_j$ does not depend on $i$ (Appendix~\ref{app:rec}). If $Df$ is Lipschitz near $\bX_j$, Taylor's theorem gives $\bfeta_i=\beta_i\delta\bzeta_j+O(\delta^2)$, with $\bzeta_j$ independent of $i$, so the opposite coefficients of a symmetric pair cancel in~\eqref{eq:avg}, which gives~(iii). Only this expansion uses the smoothness of $Df$: for a merely Lipschitz $f$, the coding mismatches are $O(\delta)$ without this structure, and \mbox{so is the error.}

Unlike the nearest response of~(ii), \eqref{eq:ls} recovers all predictions of affine models exactly when at least $K$ responses are accepted and \mbox{all are honest.} Part~(iii) does not contradict (ii), whose worst-case model may depend \mbox{on $\delta$.} Theorem~\ref{thm:rec} assumes that the accepted responses are honest. Section~\ref{sec:dec} describes how ReSyst chooses the $E$ responses to reject; for nonlinear models, the coding mismatch can make \mbox{it keep a Byzantine response.}

\textbf{Limits of model-agnostic coding.} With few workers, every placement and decoder admits a fault pattern that defeats it \mbox{for some Lipschitz model.}
\begin{proposition}[Worker requirement]\label{prop:limit}
Let the $K$ queries be distinct, and consider any $N$ coded queries and any decoder. If $N<K(S+2E+1)$, then for some query $j$ and some $S$ stragglers, at most $E$ Byzantine workers chosen with knowledge of $f$ force
\begin{equation}\label{eq:limit}
\sup_f\|\widehat{\bY}_j-\bY_j\|\ge\tfrac12Ld_{\min},
\end{equation}
where the supremum is over $L$-Lipschitz \mbox{models $f$.}
\end{proposition}
Appendix~\ref{app:limit} proves it. It holds for every scheme, ApproxIFER included. Thus, an arbitrarily small worst-case error over all \mbox{$L$-Lipschitz} models takes replication's $K(S+2E+1)$ workers, many more than the $K+2E+S$ that recover affine models exactly (Theorem~\ref{thm:grs}). The gap arises because admissible faults can make two Lipschitz models produce identical received responses even when their predictions differ at a query. With one straggler and no Byzantine workers, achieving arbitrarily small worst-case error requires $2K$ workers, which ReSyst attains: each query keeps its systematic worker or its nearby parity worker, so the error is $O(\delta)$ \mbox{by Theorem~\ref{thm:rec}(i).}

\section{Joint Algebraic Byzantine Decoding}\label{sec:dec}
In this section, we present our proposed decoder, which must find the honest responses without knowing $\bY$, although they need not lie in the code. It scores sets of faulty workers by a syndrome residual (Section~\ref{sec:joint}), finds a first set with an error locator shared by all outputs (Section~\ref{sec:locator}), and refines it (Section~\ref{sec:refine}), with its implementation \mbox{in Section~\ref{sec:impl}.}

\subsection{Syndrome-Based Support Selection}\label{sec:joint}
We seek workers whose removal makes the other responses consistent with the code. Rejecting the Byzantine responders leaves responses that a codeword fits up to the coding mismatch, whereas a missed corruption generally cannot be fitted. We therefore score a set ${\cT\subseteq\cA}$ by its \emph{residual}, the squared error of the best fit of a codeword to \mbox{the responses outside $\cT$:}
\begin{equation}\label{eq:psiT}
\Psi_{\cT}=\min_{\bY'}\|\bZ_{\cA\setminus\cT}-\bY'\bG_{\cA\setminus\cT}\|_F^2.
\end{equation}
Unlike~\eqref{eq:ls}, which keeps the accepted systematic responses fixed, this fit adjusts all $K$ predictions. For $\cT=\cB$, the fit $\bY'=\bY$ leaves only the coding mismatch, so $\Psi_{\cB}\le\|\bfeta_{\cA\setminus\cB}\|_F^2$, which is zero for affine models. The residual depends on the responses only through their \emph{syndrome}, their component orthogonal to the code, which eliminates the unknown $\bY$ (Section~\ref{sec:impl}). For a hypothesized number $e\in\{1,\ldots,E\}$ of Byzantine responders, which ReSyst \mbox{sets to $e=E$, we seek}
\begin{equation}\label{eq:supp}
\cT_e^\star\in\argmin_{\substack{\cT\subseteq\cA\\|\cT|=e}}\Psi_{\cT}.
\end{equation}
This objective exploits the common support across the $C$ outputs. Exhaustive search requires $\binom{m}{e}$ evaluations. We instead use an algebraic initialization and \mbox{local refinement.}

\subsection{Joint Algebraic Error Locator}\label{sec:locator}
For joint localization across outputs, we draw on real-valued error correction~\cite{wolf83,marshall84,takos08,roth20,candes05}, joint sparse recovery~\cite{cotter05,tropp06}, interleaved Reed--Solomon decoding~\cite{metzner,irs,subramaniam19}, and joint rational-function recovery~\cite{kaltofen17,guerrini19}. To avoid enumerating supports, we exploit the polynomial representation in~\eqref{eq:grsresp}. We first consider responses without coding mismatch, which, by~\eqref{eq:grsresp}, satisfy $Q(t_i)\bZ_i=\bP(t_i)+Q(t_i)\bB_i$. The \emph{error-locator polynomial} $\Lambda_{\cB}(z)=\prod_{b\in\cB}(z-t_b)$, which vanishes at the nodes of the Byzantine responders, annihilates the corruptions:
\begin{equation}\label{eq:key}
\Lambda_{\cB}(t_i)Q(t_i)\bZ_i=(\Lambda_{\cB}\bP)(t_i),\qquad i\in\cA,
\end{equation}
where $\deg(\Lambda_{\cB}\bP)<K+|\cB|$. With coding mismatch,~\eqref{eq:key} gains the term $\Lambda_{\cB}(t_i)Q(t_i)\bfeta_i$. Rather than fit a rational function per output, we fit a common locator after \mbox{eliminating the numerator.}

\textbf{Numerator elimination.} Up to the coding mismatch, a locator of degree at most $e$ that vanishes at the Byzantine nodes turns the responses, scaled by its values and by $Q$, into evaluations of a polynomial of degree below $K+e$, by~\eqref{eq:key}. We therefore choose the locator whose scaled responses come closest to such evaluations. For $1\le e\le E<p$, where $p=m-K$, let $\Lambda_{\blambda}=\sum_{q=0}^e\lambda_qT_q$, $\blambda\in\RR^{e+1}$, with Chebyshev polynomials $T_q$ ($|T_q|\le1$ on $[-1,1]$), and define the \emph{misfit}
\begin{equation}\label{eq:misfit}
R(\blambda)=\min_{\bg}\textstyle\sum_{i\in\cA}\|\Lambda_{\blambda}(t_i)Q(t_i)\bZ_i-\bg(t_i)\|^2
\end{equation}
over vectors $\bg$ of $C$ polynomials of degree below $K+e$. Without coding mismatch, $R(\blambda)=0$ if $\Lambda_{\blambda}$ vanishes at the Byzantine nodes, as in~\eqref{eq:key}, and, if at least $K+e$ responders are honest, \mbox{only then (Appendix~\ref{app:dec}).}

\begin{definition}\label{def:loc}
For $1\le e\le E$, the \emph{algebraic locator} selects
\begin{equation*}
\blambda_e\in\argmin_{\|\blambda\|=1}R(\blambda)
\end{equation*}
and returns the $e$ responders $\cT_e$ with the smallest $|\Lambda_{\blambda_e}(t_i)|$, breaking \mbox{ties arbitrarily.}
\end{definition}
\begin{algorithm}[!t]
\caption{GRS decoder for one group of queries}\label{alg:decoder}
\begin{algorithmic}[1]
\REQUIRE responders $\cA$ and their responses $\bZ_{\cA}\in\RR^{C\times m}$; generator matrix $\bG\in\RR^{K\times N}$ of a systematic Berrut code and its nodes $t_i$, $i\in[N]$; number $e\in\{0,\ldots,E\}$ of responses to reject; cap $r$ on the exchanges per start
\ENSURE rejected set $\cT\subseteq\cA$ of size $e$, and estimate $\widehat {\bY}$ of $\bY$
\STATE $\cT\gets\varnothing$
\IF{$e\ge1$}
\STATE compute $\blambda_e$ by Definition~\ref{def:loc}
\STATE $\cS_1\gets$ the $e$ responders with the smallest $|\Lambda_{\blambda_e}(t_i)|$
\STATE $\cS_2\gets\varnothing$; $e$ times, add $\arg\min_{i\in\cA\setminus\cS_2}\Psi_{\cS_2\cup\{i\}}$
\FOR{$u=1,2$}
\FOR{at most $r$ exchanges}
\STATE find $i\in\cS_u$ and $i'\in\cA\setminus\cS_u$ minimizing $\Psi_{\cS'}$ for $\cS'=(\cS_u\setminus\{i\})\cup\{i'\}$
\STATE \textbf{if} $\Psi_{\cS'}\ge\Psi_{\cS_u}$ \textbf{then break}, \textbf{else} $\cS_u\gets\cS'$
\ENDFOR
\ENDFOR
\STATE $\cT\gets\cS_2$ if $\Psi_{\cS_2}<\Psi_{\cS_1}$, and $\cT\gets\cS_1$ otherwise
\ENDIF
\STATE return $\bZ_j$ for the systematic responders $j\notin\cT$, and reconstruct the other predictions by~\eqref{eq:ls}
\end{algorithmic}
\end{algorithm}
As $R$ is a quadratic form in $\blambda$, $\blambda_e$ is an eigenvector of the smallest eigenvalue of an $(e+1)\times(e+1)$ matrix (Section~\ref{sec:impl}), so one locator serves all outputs without a rational fit \mbox{per output.}

\subsection{Support Refinement}\label{sec:refine}
The algebraic locator and~\eqref{eq:psiT} minimize different residuals. Algorithm~\ref{alg:decoder} therefore refines its support and an independent greedy start~\cite{cotter05,tropp06} by single-worker exchanges~\cite{hawkins94} and retains the refined support with the smaller residual, preferring the algebraic start on ties. Every exchange decreases the residual, so the refinement stops even without a cap, but the number of exchanges is then bounded only by the number $\binom{m}{e}$ of candidate sets; a constant cap $r$, an input of Algorithm~\ref{alg:decoder}, \mbox{bounds the cost (Section~\ref{sec:impl}).}

Without coding mismatch, if $m\ge K+E+|\cB|$, the algebraic start with $e=E$ contains every Byzantine responder and equals $\cB$ if $|\cB|=E$; its residual is then zero, so, whatever the cap, neither an exchange nor the greedy start replaces it. Hence, for systematic $\bG$, affine $f$, and $N\ge K+2E+S$, Algorithm~\ref{alg:decoder} with $e=E$, in exact arithmetic, returns $\bY$ in polynomial time for any corruptions (Appendix~\ref{app:dec}). For nonlinear models, the coding mismatch may make an incorrect set fit the responses better than the Byzantine set, so we evaluate localization \mbox{empirically (Section~\ref{sec:res-acc}).}

\subsection{Implementation and Complexity}\label{sec:impl}
\textbf{Residuals.} Let the rows of $\bH\in\RR^{p\times m}$ form an orthonormal basis of the null space of $\bG_{\cA}$, so that $\bH$, whose columns $\bh_i$ are indexed by the responders $i\in\cA$, is a parity-check matrix: $\bG_{\cA}\bH^{\tr}=\bzero$. Multiplying~\eqref{eq:resp} by $\bH^{\tr}$ gives \mbox{the syndrome}
\begin{equation}\label{eq:syn}
\bS=\bZ_{\cA}\bH^{\tr}=\bfeta_{\cA}\bH^{\tr}+\textstyle\sum_{b\in\cB}\bB_b\bh_b^{\tr},
\end{equation}
which eliminates $\bY$ but retains the coding mismatch and the corruptions. Rejecting $\cT$ amounts to giving each response in $\cT$ a free correction. With $\mathbf 1_{\cT}$ having as columns the unit vectors $\mathbf 1_i\in\RR^m$ of the responders $i\in\cT$, and the \mbox{corrections collected in $\bW$,}
\begin{equation}\label{eq:psisyn}
\Psi_{\cT}=\min_{\bY',\bW}\|\bZ_{\cA}-\bY'\bG_{\cA}-\bW\mathbf 1_{\cT}^{\tr}\|_F^2=\min_{\bW}\|\bS-\bW\bH_{\cT}^{\tr}\|_F^2,
\end{equation}
since $\bH^{\tr}\bH$ is the orthogonal projector onto the orthogonal complement of the row space of $\bG_{\cA}$: fitting $\bY'$ leaves $(\bZ_{\cA}-\bW\mathbf 1_{\cT}^{\tr})\bH^{\tr}\bH$, whose norm equals that of $(\bZ_{\cA}-\bW\mathbf 1_{\cT}^{\tr})\bH^{\tr}=\bS-\bW\bH_{\cT}^{\tr}$, as $\bH\bH^{\tr}=\bI_p$. Any $p$ columns of $\bH$ are linearly independent: if $\sum_{i\in\cT}x_i\bh_i=\bzero$ for a set $\cT\subseteq\cA$ of at most $p$ responders, the vector of the $x_i$, $i\in\cT$, extended by zeros, is orthogonal to the rows of $\bH$, so it lies in the row space of $\bG_{\cA}$; this codeword vanishes at no fewer than $m-p=K$ responders, so it is zero by Theorem~\ref{thm:grs}. Hence, for $|\cT|\le p$, the block $\bPi_{\cT,\cT}=\bH_{\cT}^{\tr}\bH_{\cT}$ of the projector $\bPi=\bH^{\tr}\bH$ is invertible. With $\bV=\bZ_{\cA}\bPi$, so that $\bS\bH_{\cT}=\bV_{\cT}$, the normal equations give the minimizing $\bW=\bV_{\cT}\bPi_{\cT,\cT}^{-1}$, whose fit is orthogonal to the residual, so every candidate residual \mbox{follows without refitting:}
\begin{equation}\label{eq:update}
\Psi_{\cT}=\Psi_{\varnothing}-\langle \bV_{\cT},\bV_{\cT}\bPi_{\cT,\cT}^{-1}\rangle_F.
\end{equation}

\textbf{Locator and cost.} Let the rows of $\bU_e\in\RR^{(p-e)\times m}$ form an orthonormal basis of the orthogonal complement of the polynomial value vectors $(g(t_i))_{i\in\cA}$, $\deg g<K+e$, a dual GRS code~\cite{macwilliams}, and let $\bD_Q$ and $\bD_{\blambda}$ be the diagonal matrices of $Q(t_i)$ and $\Lambda_{\blambda}(t_i)$. Projecting the scaled responses onto \mbox{this complement gives}
\begin{equation}\label{eq:Rmat}
R(\blambda)=\|\bZ_{\cA}\bD_Q\bD_{\blambda}\bU_e^{\tr}\|_F^2,
\end{equation}
which is quadratic in $\blambda$, as $\bD_{\blambda}$ is linear in $\blambda$. The bases $\bH$ and $\bU_e$, the values $Q(t_i)$ and $T_q(t_i)$, and $\bPi$ cost $O(m^3)$ once per responder set. For fixed $E$, $S$, and $r$, and $N=2(K+E)+S$, so that $m,p=\Theta(K)$, online localization costs $O(CK^2)$ per group, plus $O(K^3)$ when the responder set changes, versus $O(CK^3)$ for ApproxIFER's per-output fits. The known denominator, not the sharing of one locator, saves the factor~$K$: each output's responses enter~\eqref{eq:Rmat} and $\bV$ only through products with these quantities, which depend only on the responder set, at $O(K^2)$ per output, and only the $e+1$ coefficients of $\Lambda_{\blambda}$ are unknown. ApproxIFER's unknown denominator $\widetilde Q$ multiplies each output's responses, so the matrix of its linear system, whose unknowns are the coefficients of $\widetilde P$ and $\widetilde Q$, changes with the output and is factored $C$ times, at $O(K^3)$ each. We count operations and do not \mbox{measure runtime.}

\begin{table}[!t]
\centering
\caption{Compared schemes. Berrut: Berrut interpolation of the accepted responses; Alg.~1: lines 1--10 of Algorithm~\ref{alg:decoder} with $e=E$. Oracle localization replaces the locator by rejecting exactly the Byzantine responders. \dg: ours.}
\label{tab:schemes}
\footnotesize\renewcommand{\arraystretch}{1.05}
\setlength{\tabcolsep}{4pt}
\begin{tabular}{@{}llll@{}}
\toprule
Scheme&Nodes $t_i$&Locator&Reconstruction\\
\midrule
BACC~\cite{bacc}&$\cos\tfrac{i\pi}{N-1}$&none&Berrut\\
App.&$\cos\tfrac{i\pi}{N}$&ApproxIFER's&Berrut\\
ReApp\dg&$\cos\tfrac{i\pi}{N}$&Alg.~1&Berrut\\
DCT~\cite{rbacc}&$\cos\tfrac{(2i+1)\pi}{2N}$&DCT, per logit&subtraction, Berrut\\
DCT-J\dg&$\cos\tfrac{(2i+1)\pi}{2N}$&DCT, joint&subtraction, Berrut\\
GCC~\cite{gcc_adv,gcc_adv2}&$\tfrac{i}{N-1}$&none&smoothing spline\\
Syst.\dg&Section~\ref{sec:nodes}&none&\eqref{eq:ls}\\
ReSyst\dg&Section~\ref{sec:nodes}&Alg.~1&\eqref{eq:ls}\\
\bottomrule
\end{tabular}
\end{table}

\section{Numerical Results}\label{sec:exp}
In this section, we evaluate ReSyst in the settings of ApproxIFER~\cite{approxifer}. After the setup (Section~\ref{sec:setup}), we ask whether the encoding or the locator matters more and how ReSyst compares with other schemes under Byzantine workers (Section~\ref{sec:res-acc}), how it handles fewer Byzantine workers than $E$ and every pair of Byzantine workers (Section~\ref{sec:res-gate}) or stragglers only (Section~\ref{sec:res-strag}), and how it depends on $N$ and the \mbox{offset $\delta$ (Section~\ref{sec:res-fewer}).}

\textbf{What is proved and what is measured.} For affine models and $N\ge K+2E+S$, ReSyst returns every prediction exactly, in exact arithmetic (Theorem~\ref{thm:grs} and Appendix~\ref{app:dec}). For Lipschitz models, Theorem~\ref{thm:rec} bounds the reconstruction error when the accepted responses are honest and every missing prediction keeps a nearby accepted parity response. No result guarantees localization for nonlinear models, as the coding mismatch can make a wrong set fit the responses better (Section~\ref{sec:refine}). The experiments therefore measure how often ReSyst rejects the Byzantine workers and how \mbox{accurate its predictions are.}

\subsection{Experimental Setup}\label{sec:setup}
\textbf{Models and data.} We use the ResNet-18 models of~\cite{parm} for MNIST~\cite{mnist} and Fashion-MNIST~\cite{fmnist}, the six CIFAR-10~\cite{cifar} models of~\cite{phan21}, which include the five architectures of~\cite{approxifer}, and the CIFAR-100 ResNet-18 of~\cite{resnet18c100}, with uncoded accuracies of 99.3\%, 93.0\%, 92.9--94.1\% (93.1\% for the ResNet-18), and 79.3\% ($C=100$ for CIFAR-100). We randomly partition 10,000 test images into groups of $K$ (833 groups for $K=12$, four images unused) and share three fault draws per group across schemes; each draw selects $S$ stragglers then $E$ Byzantine responders uniformly without replacement. For speech, we use the SUPERB~\cite{superb} keyword-spotting checkpoint based on wav2vec~2.0~\cite{wav2vec2} for Speech Commands~\cite{speechcommands} (checkpoint \url{superb/wav2vec2-base-superb-ks}; 12 classes, 3,081 test clips, 256 groups); a query is a raw 16,000-sample waveform. For text, we use DistilBERT~\cite{distilbert} fine-tuned on AG News~\cite{agnews} by TextAttack~\cite{textattack} (checkpoint \url{textattack/distilbert-base-uncased-ag-news}; 4 classes, 7,600 test texts, 633 groups). As tokens are discrete, a query holds the word embeddings of the first 64 tokens, padded and attended in full, making the model a function of a real-valued input. The uncoded accuracies are 96.4\% and 92.4\%; the latter's model card reports 94.8\% with up to \mbox{128 tokens.}

\textbf{Corruptions.} As in~\cite{approxifer}, we add Gaussian noise of standard deviation $\sigma$. With $\sigma=10$, a corruption has norm about $\sigma\sqrt C$ (31.6 or 100 for the images), 1.5--7.8 times the median clean logit norms of 20.2, 20.8, 6.1, and 12.8, and 1.5 and 3.1 times those of speech and text. CIFAR logits sum to zero within $10^{-3}$, so a sum check localizes Gaussian corruptions in at least 99.9\% of groups. We therefore also test \emph{substitution}, which replaces each faulty response by the logits of a distinct test input drawn uniformly outside the group, with the faulty workers drawn anew. Zero-sum noise, Gaussian noise projected onto the zero-sum vectors and rescaled to the same expected energy, changes every accuracy of Table~\ref{tab:byz} by at most 0.6 points. Uniform draws of faulty workers test typical faults rather than the worst case \mbox{of the threat model.}

\textbf{Schemes.} Table~\ref{tab:schemes} summarizes the compared schemes. Syst.\ uses ReSyst's encoding and reconstruction but accepts every received response, without locating Byzantine workers. ReApp uses App.'s encoding and reconstruction but locates Byzantine workers with Algorithm~\ref{alg:decoder}. With Byzantine workers, all schemes use ApproxIFER's $N=2(K+E)+S$ workers, so comparisons are at equal worker count, and Fig.~\ref{fig:workers} covers smaller and larger $N$. For Robust BACC~\cite{rbacc} (DCT), we set the code dimension, which~\cite{rbacc} optimizes, to $K_1=K$; our variant DCT-J locates errors jointly across logits. For adversarial GCC~\cite{gcc_adv,gcc_adv2} (GCC), we encode with the cubic spline through the queries at the points $j/(K-1)$ and decode with a cubic smoothing spline over all responses, at its best smoothing parameter on the test set, which favors it. We also tuned the encoder smoothing of~\cite{gcc_adv,gcc_adv2} together with the decoder smoothing on the test set: with two Byzantine workers, every tested encoder smoothing weight between $10^{-6}$ and $10^{-2}$ lowered the accuracy on all four image tasks, so zero encoder smoothing performed best, and we \mbox{use it throughout.} We do not compare with ParM, whose parity models need training \mbox{for each model.}

\textbf{Baseline.} App.\ departs from the nodes and signs of ApproxIFER (Section~\ref{sec:prelim}), mostly in its favor. With its own nodes and signs, ApproxIFER is 13.4--28.8 points less accurate than App.\ with one straggler. With Byzantine workers, it is up to 2.3 points less accurate on the image and text tasks, except with two substitutions, where it is 0.1 points more accurate on MNIST and 0.9 points more accurate on CIFAR-100, but on speech, it is 1.4 points more accurate under Gaussian noise and 1.3 points more accurate under substitution. BACC's nodes are more accurate with two or three stragglers, and on MNIST with $K=8$ and $S=2$, ApproxIFER with its own nodes and signs is 0.6 points more accurate \mbox{than ReSyst.}

\textbf{Offset.} Our experiments use $\delta=0.01$ and $r=10$ exchanges per start. An exploratory test-set sweep found a broad plateau, so the test accuracies of ReSyst may be slightly optimistic. We then checked $\delta=0.01$ on the first 5,000 training images of MNIST, Fashion-MNIST, and CIFAR-10, outside the test sets but used in training: with $E=2$ and $10^{-4}\le\delta\le0.2$, it is best under Gaussian noise and within 0.8 points under substitution. CIFAR-100 uses \mbox{it unchanged.}

\textbf{Reporting.} A trial is a group with one fault draw. Accuracy is the share of queries labeled correctly, and exact localization is the share of trials with $E$ Byzantine workers whose rejected set is the Byzantine set. Differences use printed values when both operands are tabulated and unrounded values otherwise. Bootstrap intervals are paired percentile intervals (pointwise, 95\%, 2000 resamples of groups with their fault draws). We evaluate~\eqref{eq:psiT} in double precision; computing it by projection or by~\eqref{eq:update}, which falls back to projection below $10^{-8}\Psi_{\varnothing}$ to avoid cancellation, rejects the same sets in all 25,326 two-fault trials under Gaussian noise \mbox{($\sigma=10$) or substitution.}

\begin{table}[!t]
\centering
\caption{Accuracy (\%) with two Byzantine workers for each encoding and locator, $K=12$, $N=28$, $\sigma=10$. Encodings: App.'s nodes with Berrut interpolation, and ReSyst's with reconstruction~\eqref{eq:ls}. Locators: App.'s and Alg.~1. App.'s encoding with its own locator is App., and with Alg.~1 it is ReApp; ReSyst's encoding with Alg.~1 is ReSyst. \dg: ours. \mbox{Bold: highest accuracy.}}
\label{tab:fact}
\setlength{\tabcolsep}{2.1pt}
\footnotesize\renewcommand{\arraystretch}{1.0}
\begin{tabular}{@{}lrrrr@{\hspace{5pt}}rrrr@{}}
\toprule
&\multicolumn{4}{c}{Gaussian}&\multicolumn{4}{c}{Substitution}\\
\cmidrule(lr){2-5}\cmidrule(l){6-9}
\begin{tabular}[b]{@{}l@{}}Encoding and\\reconstruction\end{tabular}&\multicolumn{2}{c}{App.}&\multicolumn{2}{c}{ReSyst\dg}&\multicolumn{2}{c}{App.}&\multicolumn{2}{c}{ReSyst\dg}\\
Locator&App.&Alg.~1\dg&App.&Alg.~1\dg&App.&Alg.~1\dg&App.&Alg.~1\dg\\
\midrule
MNIST&95.2&97.8&97.4&\textbf{98.9}&91.1&\textbf{95.1}&94.4&\textbf{95.1}\\
F-MNIST&78.5&81.9&91.5&\textbf{92.3}&76.4&78.5&88.6&\textbf{89.5}\\
CIFAR-10&89.7&90.4&92.8&\textbf{92.9}&84.3&85.5&88.8&\textbf{89.1}\\
CIFAR-100&71.6&71.9&\textbf{79.1}&\textbf{79.1}&66.7&67.5&75.0&\textbf{75.3}\\
Speech&65.4&68.7&93.7&\textbf{94.4}&63.7&66.3&91.3&\textbf{92.0}\\
Text&88.9&91.3&90.7&\textbf{91.9}&86.5&88.0&88.7&\textbf{89.2}\\
\bottomrule
\end{tabular}
\end{table}

\begin{table*}[!t]
\centering
\caption{Accuracy (\%) with exactly $E$ Byzantine workers at ApproxIFER's budget $N=2(K+E)$, $K=12$, $S=0$, ResNet-18 (uncoded: 99.3, 93.0, 93.1, and 79.3). \dg: ours. \mbox{Bold: highest accuracy.}}
\label{tab:byz}
\setlength{\tabcolsep}{3.2pt}
\footnotesize\renewcommand{\arraystretch}{1.0}
\begin{tabular}{@{}lr@{\hspace{4pt}}rrrrrrr@{\hspace{8pt}}rrrrrrr@{}}
\toprule
&&\multicolumn{7}{c}{Gaussian noise, $\sigma=10$}&\multicolumn{7}{c}{Substitution}\\
\cmidrule(lr){3-9}\cmidrule(l){10-16}
Dataset&$E$&App.&ReApp\dg&DCT&DCT-J\dg&GCC&Syst.\dg&ReSyst\dg&App.&ReApp\dg&DCT&DCT-J\dg&GCC&Syst.\dg&ReSyst\dg\\
\midrule
MNIST&1&96.5&98.2&96.0&96.4&97.3&97.4&\textbf{99.1}&94.4&96.5&94.6&95.2&95.5&95.7&\textbf{96.7}\\
&2&95.2&97.8&93.0&94.3&96.0&95.7&\textbf{98.9}&91.1&\textbf{95.1}&89.9&91.3&92.6&92.9&\textbf{95.1}\\
&3&94.6&97.5&91.1&92.5&94.9&94.2&\textbf{98.7}&89.6&\textbf{94.4}&86.7&88.6&90.6&90.4&\textbf{94.4}\\
\midrule
F-MNIST&1&78.8&80.8&81.2&81.7&85.1&91.1&\textbf{92.5}&77.7&78.6&80.5&81.3&84.1&89.7&\textbf{90.7}\\
&2&78.5&81.9&76.6&78.0&84.0&89.2&\textbf{92.3}&76.4&78.5&74.7&76.7&81.9&87.0&\textbf{89.5}\\
&3&78.4&82.6&73.9&74.4&82.2&87.7&\textbf{92.1}&75.5&78.2&72.1&73.2&79.5&84.9&\textbf{88.9}\\
\midrule
CIFAR-10&1&89.7&90.2&86.7&87.3&89.1&90.3&\textbf{93.1}&87.2&87.3&86.4&88.5&89.3&89.8&\textbf{90.4}\\
&2&89.7&90.4&83.1&83.9&86.5&87.9&\textbf{92.9}&84.3&85.5&80.3&85.0&87.4&87.0&\textbf{89.1}\\
&3&89.6&90.5&81.0&83.0&84.2&85.9&\textbf{92.8}&82.7&85.1&75.6&82.4&86.4&84.9&\textbf{88.3}\\
\midrule
CIFAR-100&1&72.1&72.3&66.6&69.9&73.4&76.4&\textbf{79.3}&69.3&69.5&62.3&71.4&74.2&76.1&\textbf{76.5}\\
&2&71.6&71.9&59.3&67.7&71.3&73.8&\textbf{79.1}&66.7&67.5&52.1&68.6&72.0&73.7&\textbf{75.3}\\
&3&72.8&73.2&56.6&66.3&68.9&72.1&\textbf{79.0}&66.3&68.8&47.8&66.4&70.1&71.5&\textbf{74.7}\\
\bottomrule
\end{tabular}
\end{table*}

\begin{table}[!t]
\centering
\caption{Accuracy (\%) of five other CIFAR-10 networks: uncoded on all 10,000 test images (Unc.), one straggler ($S=1$) with $K=8$ and $N=9$, and two Byzantine workers ($E=2$) with $K=12$ and $N=28$. \dg: ours. Bold: highest \mbox{accuracy.}}
\label{tab:nets}
\setlength{\tabcolsep}{0.6pt}
\footnotesize\renewcommand{\arraystretch}{1.0}
\begin{tabular}{@{}lr@{\hspace{1.6pt}}rr@{\hspace{1.6pt}}rrr@{\hspace{1.6pt}}rrr@{}}
\toprule
&&\multicolumn{2}{c}{$S=1$}&\multicolumn{3}{c}{Gaussian, $E=2$}&\multicolumn{3}{c}{Substitution, $E=2$}\\
\cmidrule(lr){3-4}\cmidrule(lr){5-7}\cmidrule(l){8-10}
Network&Unc.&App.&ReSyst\dg&App.&ReApp\dg&ReSyst\dg&App.&ReApp\dg&ReSyst\dg\\
\midrule
VGG-16&94.0&81.2&\textbf{85.7}&88.5&91.0&\textbf{93.8}&84.1&85.7&\textbf{89.9}\\
ResNet-34&93.3&81.0&\textbf{85.0}&90.0&90.7&\textbf{93.2}&84.4&85.9&\textbf{89.4}\\
ResNet-50&93.7&80.8&\textbf{85.5}&90.0&90.8&\textbf{93.5}&84.4&85.9&\textbf{89.5}\\
DenseNet-161&94.1&81.5&\textbf{85.7}&90.5&91.0&\textbf{93.9}&84.7&85.8&\textbf{90.0}\\
GoogLeNet&92.9&77.4&\textbf{84.6}&87.7&88.5&\textbf{92.7}&82.7&84.2&\textbf{88.9}\\
\bottomrule
\end{tabular}
\end{table}

\subsection{Byzantine Workers}\label{sec:res-acc}
\textbf{Localization cannot compensate for coding mismatch.} Table~\ref{tab:fact} changes the encoding and the locator separately at $E=2$. On speech with Gaussian noise, replacing only App.'s locator with Algorithm~\ref{alg:decoder} raises exact localization from 14.6\% to 95.2\%, yet accuracy rises by only 3.3 points. Replacing only App.'s encoding and reconstruction with those of ReSyst raises accuracy by 28.3 points. App.'s coded queries mix the waveforms of different clips, so even with oracle localization, App.\ trails the uncoded model by 27.4 points. On Fashion-MNIST, CIFAR-10, CIFAR-100, and speech, the encoding and reconstruction gain 2.5--28.3 points, more than the locator, whichever of the two changes first. On text, where App.\ with oracle localization trails the uncoded model by at most 0.7 points, and on MNIST, which change gains more depends on the order. Exact localization and accuracy can differ: ReSyst localizes both faults in only 61.3\% of these speech trials, yet it is 25.7 points more accurate than ReApp. On App.'s encoding, Algorithm~\ref{alg:decoder} raises exact localization in all 12 settings, by 4.8--80.6 points under Gaussian noise and by 20.2--58.2 points under substitution, and is at least as accurate as ApproxIFER's locator in all 24 comparisons, by 0.3--4.0 points on App.'s encoding and by 0.0--1.5 points \mbox{on ReSyst's encoding.}

ReSyst outperforms the external baselines with $E=1,2,3$ Byzantine workers at ApproxIFER's budget (Table~\ref{tab:byz}). Under Gaussian noise, it is the most accurate scheme in all 12 settings, 2.6--13.8 points more accurate than App.\ and 0.9--11.7 points more accurate than ReApp. Under substitution, it is the most accurate or tied with ReApp, 2.3--13.4 points more accurate than App. The DCT-based schemes trail ReSyst by at least 1.5 points, and GCC, which locates no fault, trails it by at least 1.1 points. Without faults, the encoding and reconstruction of GCC \mbox{already cost 0.1--5.4 points.}

\textbf{Uncertainty.} The bootstrap intervals of the gains of ReSyst over App.\ and ReApp in Table~\ref{tab:byz} have half-widths at most 0.8 points. They exclude zero for every gain except the three over ReApp \mbox{on MNIST under substitution.}

\textbf{Other networks.} The lead of ReSyst holds for the five other CIFAR-10 networks with $E=2$ (Table~\ref{tab:nets}): it is at least 2.5 points more accurate than App.\ and ReApp under Gaussian noise and at least 3.5 points more accurate \mbox{under substitution.}

\textbf{Effect of the corruption magnitude.} Rejecting $E$ responses pays against large corruptions. At $E=2$, as in~\cite{approxifer}, we vary $\sigma\in\{1,10,100\}$ on the image tasks. Relative to Syst., ReSyst is within 0.1 points at $\sigma=1$ and gains 3.1--5.3 points at $\sigma=10$ and 5.7--6.3 points at $\sigma=100$. It is at least 1.9 points more accurate than App.\ at every $\sigma$. At $\sigma=1$, Algorithm~\ref{alg:decoder} trails ApproxIFER's locator by 1.5--3.5 points on App.'s encoding but leads it by 0.1--1.4 points on ReSyst's encoding. At $\sigma=100$, it is at least as accurate \mbox{on both encodings.}

\textbf{Missed faults.} Across all six tasks under substitution with two Byzantine workers, ReSyst rejects both in only 42.8--55.7\% of trials, and its accuracy is 3.1--4.1 points below that with oracle localization. Algorithm~\ref{alg:decoder} misses a Byzantine worker in 6,276 of these 12,663 trials. In all but one of these misses, the Byzantine pair has a larger residual~\eqref{eq:psiT} than the selected pair, so exhaustive search would also miss. Under Gaussian noise with $\sigma=10$ and substitution, the refined greedy start alone localizes exactly in 18,130 of the 25,326 trials, and Algorithm~\ref{alg:decoder} localizes exactly in 18,129. Similar counts need not mean the same localized pairs, and the algebraic start ensures exactness for \mbox{affine models.}

\textbf{Stragglers and Byzantine workers together.} With $S=2$ random stragglers and $E=2$ Byzantine workers at $N=2(K+E)+S=30$, ReSyst is more accurate than App., ReApp, and Syst.\ on every image task under both corruptions, by 3.8--14.3 points over App.\ and by 0.5--11.4 \mbox{points over ReApp.}

\begin{table}[!t]
\centering
\caption{Accuracy (\%) with $|\cB|\le E$ Byzantine workers, $E=2$, $N=28$, Gaussian noise ($\sigma=10$), models of \mbox{Section~\ref{sec:setup}.} App., all: App.\ accepting every response; App.\ and ReSyst reject $E$ responses. \dg: ours. Bold: highest accuracy \mbox{for each $|\cB|$.}}
\label{tab:fewer}
\setlength{\tabcolsep}{3pt}
\footnotesize\renewcommand{\arraystretch}{1.0}
\begin{tabular}{@{}llrrrrrr@{}}
\toprule
$|\cB|$&Scheme&MNIST&F-MNIST&CIFAR-10&CIFAR-100&Speech&Text\\
\midrule
0&App., all&\textbf{98.9}&84.3&91.7&73.8&70.6&\textbf{92.0}\\
&App.&96.8&81.4&89.7&70.7&67.3&90.1\\
&ReSyst\dg&98.8&\textbf{92.5}&\textbf{92.8}&\textbf{79.1}&\textbf{94.9}&91.1\\
\midrule
1&App.&96.4&80.3&89.8&71.5&66.4&89.9\\
&ReSyst\dg&\textbf{97.7}&\textbf{92.3}&\textbf{91.8}&\textbf{78.4}&\textbf{94.4}&\textbf{90.9}\\
\midrule
2&App.&95.2&78.5&89.7&71.6&65.4&88.9\\
&ReSyst\dg&\textbf{98.9}&\textbf{92.3}&\textbf{92.9}&\textbf{79.1}&\textbf{94.4}&\textbf{91.9}\\
\midrule
\multicolumn{2}{@{}l}{Uncoded}&99.3&93.0&93.1&79.3&96.4&92.4\\
\bottomrule
\end{tabular}
\end{table}

\begin{table}[!t]
\centering
\caption{Accuracy (\%) with $S$ stragglers and $N=K+S$, $E=0$, ResNet-18 (uncoded: 99.3, 93.0, and 93.1). \dg: ours. Bold: highest \mbox{accuracy.}}
\label{tab:strag}
\setlength{\tabcolsep}{2.3pt}
\footnotesize\renewcommand{\arraystretch}{1.0}
\begin{tabular}{@{}rr@{\hspace{5pt}}rrr@{\hspace{6pt}}rrr@{\hspace{6pt}}rrr@{}}
\toprule
&&\multicolumn{3}{c}{MNIST}&\multicolumn{3}{c}{Fashion-MNIST}&\multicolumn{3}{c}{CIFAR-10}\\
\cmidrule(lr){3-5}\cmidrule(lr){6-8}\cmidrule(l){9-11}
$K$&$S$&BACC&App.&ReSyst\dg&BACC&App.&ReSyst\dg&BACC&App.&ReSyst\dg\\
\midrule
8&1&65.9&87.3&\textbf{90.4}&54.7&69.1&\textbf{84.5}&54.0&80.4&\textbf{84.9}\\
10&1&64.7&87.1&\textbf{92.0}&53.6&68.9&\textbf{85.9}&51.9&79.9&\textbf{86.2}\\
12&1&64.4&87.0&\textbf{92.9}&52.5&67.9&\textbf{86.9}&50.8&79.9&\textbf{87.0}\\
8&2&\textbf{83.6}&81.4&83.3&68.2&65.5&\textbf{77.7}&76.9&75.1&\textbf{78.2}\\
8&3&78.7&78.0&\textbf{80.2}&64.3&63.7&\textbf{74.3}&72.7&71.5&\textbf{74.1}\\
\bottomrule
\end{tabular}
\end{table}

\subsection{Fewer Byzantine Workers}\label{sec:res-gate}
We now consider fewer than $E$ Byzantine workers and then every pair of Byzantine workers. Table~\ref{tab:fewer} compares App.\ and ReSyst with $|\cB|\le E=2$ Byzantine workers at $N=28$; faults are drawn as in Section~\ref{sec:setup}, without faults once per group. Both reject $E$ responses even when fewer workers are Byzantine. Without faults, ReSyst thus rejects two honest responses and is 0.2--1.5 points less accurate than the uncoded models. App.'s locator, in turn, costs App.\ 1.9--3.3 points relative to App.\ accepting every response, so that on CIFAR-10 and CIFAR-100 App.\ is no more accurate than with two faults. For every $|\cB|\le2$, ReSyst is more accurate than App.\ on all six tasks, by 1.0--29.0 points. With one fault, ReSyst is less accurate than with two on MNIST, CIFAR-10, CIFAR-100, and text. On these tasks, its two rejections empty at least one query's cluster, leaving that query without a nearby accepted response, in 13.2--18.5\% of trials with one fault and in 1.6--2.1\% of trials with two. On Fashion-MNIST and speech, the one-fault rates are 6.1\% and 0\%, and the two accuracies tie at the printed precision. This association fits the coverage condition of Theorem~\ref{thm:rec}, which also requires \mbox{honest accepted responses.}

\textbf{Every pair of faults.} To isolate the effect of coverage, we take each of the 378 pairs of the $N=28$ workers as the Byzantine set, with $K=12$, $E=2$, and Gaussian noise with $\sigma=10$, on all 833 groups of each image task. In 8 pairs, a systematic worker and its only associated parity worker form the Byzantine set, so even oracle localization leaves that query without a nearby accepted response; by Proposition~\ref{prop:limit} with two stragglers, some pair does so for every placement with fewer than $3K=36$ workers. With oracle localization, ReSyst then classifies the affected query correctly in 11.5\%, 15.1\%, 10.8\%, and 1.1\% of cases on MNIST, Fashion-MNIST, CIFAR-10, and CIFAR-100, near chance (10\%, or 1\% on CIFAR-100). With its own decoder, it is then less accurate than App.\ on MNIST and CIFAR-10, by 3.4 and 3.8 points, but more accurate on Fashion-MNIST and CIFAR-100, by 8.9 and 0.9 points. In the other 370 pairs, it is more accurate than App.\ by 3.5--13.8 points, and over all 378 pairs, it is more accurate by 3.4--13.7 points. A larger offset lowers the amplification in these 8 pairs, from 53.4 at $\delta=0.01$ to 1.9 at $\delta=0.3$, but barely changes their bound in Theorem~\ref{thm:rec}(i), whereas the bound grows in proportion to $\delta$ in the 250 pairs that need \mbox{reconstruction under coverage.}

\textbf{Targeted attacks.} An adversary that knows the placement can also choose the corruptions. Two tests on MNIST, Fashion-MNIST, and CIFAR-10, with $K=12$, $N=2(K+E)$, $E\in\{2,3\}$, and three draws per group, use such adversaries. In the first, the Byzantine set contains the systematic worker of a query with a single parity worker and that parity worker, plus, for $E=3$, a uniformly drawn worker. If the pair corrupts consistently, adding Gaussian $\boldsymbol\nu$ with $\sigma=10$ to the systematic response and $G_{ji}\boldsymbol\nu$ to the response of its parity worker~$i$, as if the prediction were $\bY_j+\boldsymbol\nu$, Algorithm~\ref{alg:decoder} locates the Byzantine set in only 2.0--23.1\% of groups, and ReSyst may retain the corrupted systematic response; rejecting the pair instead would leave that query at about chance. In the second, the $E$ workers of each scheme nearest to a random query are Byzantine, with Gaussian noise, zero-sum Gaussian noise of equal energy, or substitution. ReSyst is then more accurate than App.\ in all 18 settings, by 0.1--12.1 points, although App.\ is more accurate on the targeted query in some settings, such as MNIST and CIFAR-10 \mbox{with $E=3$.}

\subsection{Stragglers}\label{sec:res-strag}
With $E=0$ and $N=K+S$, ReSyst uses interlaced parity nodes. On MNIST, Fashion-MNIST, and CIFAR-10, for $K=8,10,12$ with $S=1$ and $K=8$ with $S=2,3$, as in~\cite{approxifer} (Table~\ref{tab:strag}), it is 1.9--19.0 points more accurate than App.\ in all 15 settings. It is also more accurate than BACC in 14 settings; on MNIST with $K=8$ and $S=2$, BACC is 0.3 points \mbox{more accurate.} It gains mainly by preserving received systematic predictions: with one straggler, random labels for the missing predictions come within 1.1 points of ReSyst, whereas reconstruction gains 1.3--1.9 points at $S=2$ and 3.6--5.2 points at $S=3$. With one straggler and $K=8$, ReSyst is 4.0--7.2 points more accurate than App.\ on the five other CIFAR-10 \mbox{networks (Table~\ref{tab:nets}).}

\begin{figure}[!t]
\centering
\includegraphics[width=\columnwidth]{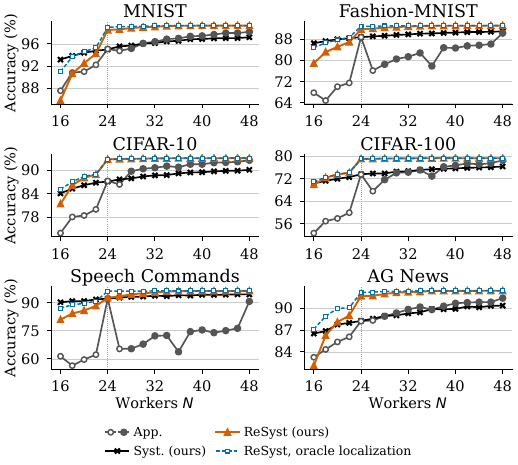}
\caption{Accuracy versus the number of workers $N$, $E=2$, Gaussian noise ($\sigma=10$), $K=12$, ResNet-18 for the images, and the speech and text models of \mbox{Section~\ref{sec:setup}.} App.\ is configured for $E'=\min\{E,\max\{0,\lfloor(N-2K)/2\rfloor\}\}$ errors (hollow circles: $E'<E$). Left of the dotted line ($N<2K$), ReSyst uses interlaced \mbox{parity nodes.}}
\label{fig:workers}
\end{figure}

\subsection{Worker Count}\label{sec:res-fewer}
Fig.~\ref{fig:workers} varies $N$ from the threshold $K+2E=16$ of Theorem~\ref{thm:grs} to $4K=48$ with $E=2$. Below ApproxIFER's budget $2(K+E)=28$, App.\ rejects only $E'<E$ responses, as its fits need $2(K+E')$ responses; with $E'=0$, it accepts every response. ReSyst rejects $E$ responses at every $N$. ReSyst is more accurate than App.\ at every $N$ on Fashion-MNIST, CIFAR-10, CIFAR-100, and speech, from $N=18$ on text, and from $N=20$ on MNIST. With $N=24$, it is more accurate than App.\ at every tested $N$: by 2.8--27.1 points at $N=28$, 0.4--5.5 points at $N=24$, and 0.23--1.43 points at App.'s most accurate $N$ (48, or 24 on speech), where the bootstrap intervals, with that $N$ re-selected per resample, exclude zero \mbox{except on speech.} At $N=28$, the original ApproxIFER formulation, with its own nodes and signs, is 2.9--25.8 points less accurate than ReSyst with $N=24$. On the image and speech tasks, App.\ peaks locally at $N=2K$, where half of its nodes are query nodes. On speech, it is at least 19.5 points less accurate than ReSyst at every other $N<4K$. Near the threshold, few interlaced parity nodes limit ReSyst. At $N=16$, it trails Syst.\ by 0.4--9.3 points. Even with oracle localization, it trails the uncoded models by 5.2--9.4 points, and on MNIST, Fashion-MNIST, and speech, it trails Syst.\ by 1.7--3.2 points, as keeping a corrupted prediction can be more accurate than rebuilding it from four interlaced parity nodes. From $N=2K=24$, the smallest $N$ with a nearby parity node for every query, to $N=48$, ReSyst leads Syst.\ on every task, by 0.4--5.6 points \mbox{at $N=24$.} By Proposition~\ref{prop:limit}, for Lipschitz models, no scheme with smaller $N$ can make the worst-case error of every single lost response \mbox{arbitrarily small.} As $N$ changes both the number and placement of parity nodes, the figure cannot isolate \mbox{the placement.}

\textbf{Rates.} To test Theorem~\ref{thm:rec}(i) and~(iii), whose rates hold as $\delta\to0$, we drop each query's systematic response in 100 groups per image task at $N=36$, where every query has a symmetric pair, and reconstruct it by~\eqref{eq:ls}, without faults. Over $0.005\le\delta\le0.08$, its median logit error has log--log slopes of 1.01--1.14 with one node of its pair and 1.70--2.02 with both. Finite offsets may cause coded queries to cross activation boundaries of the rectified linear unit (ReLU) network, which may explain the observed \mbox{slopes below two.}

\section{Conclusion}\label{sec:conc}
Berrut codes are GRS codes, so model-agnostic coded inference can locate Byzantine workers algebraically with one error locator for all outputs and decode affine models exactly with as few workers as LCC. As this structure holds at any distinct nodes, the nodes remain free to control \mbox{the coding mismatch.}

ReSyst preserves accepted systematic predictions and reconstructs the others from parity responses; if the accepted responses are honest and every query keeps a worker at or near it, the error is at most proportional to the parity offset for Lipschitz models, which is why the choice of nodes matters. Accurate localization cannot compensate for a large coding mismatch: ReSyst's encoding and reconstruction gain more than the locator on most tasks, and far more on speech. With two Gaussian faults and twice as many workers as queries, ReSyst outperforms both our ApproxIFER baseline and the original ApproxIFER formulation at their full worker budget on all six tasks. With fewer than two faults and both schemes at the full worker budget, ReSyst remains more accurate than our ApproxIFER baseline on every task, although on four tasks it is less accurate with one fault than \mbox{with two faults.}

Below the replication threshold, every model-agnostic placement admits fault patterns under which two Lipschitz models with different predictions produce identical received responses. Placements that keep partial information about every query, with decoders that use it only when coverage fails, are a natural next step. Another is deciding from the responses how many of them to reject when fewer workers are faulty than \mbox{the decoder assumes.}

\appendices
\section{Proof of Theorem~\ref{thm:grs}}\label{app:grs}
We write each weight over $Q$, show $Q>0$ and that the $P_j$ form a basis, derive the GRS and MDS properties and~\eqref{eq:grsresp}, and then decode \mbox{affine models exactly.}
\begin{IEEEproof}
\textbf{Common denominator.} Each $P_j(z)=(-1)^j\prod_{k\in[K]\setminus\{j\}}(z-\alpha_k)$, $j\in[K]$, is a polynomial of degree $K-1$. Multiplying the numerator and the denominator of $\ell_j$ in~\eqref{eq:berrut} by $\omega(z)$ gives $\ell_j(z)=P_j(z)/Q(z)$ for every $z$ that is not \mbox{a node $\alpha_k$, $k\in[K]$.}

\textbf{Positivity of $Q$.} The nodes decrease, $\alpha_0>\cdots>\alpha_{K-1}$. At a node $\alpha_k$, $k\in[K]$, every $P_j$ with $j\in[K]\setminus\{k\}$ vanishes, so $Q(\alpha_k)=P_k(\alpha_k)=(-1)^k\prod_{a\in[K]\setminus\{k\}}(\alpha_k-\alpha_a)$; exactly $k$ factors, those with $a<k$, are negative, so $Q(\alpha_k)>0$. For $t$ off the nodes, let $r$ nodes exceed $t$. Then $Q(t)=\omega(t)\sum_{a\in[K]}(-1)^a/(t-\alpha_a)$, where $\omega(t)$ has the sign $(-1)^r$. Ordered by distance from $t$, the terms of the sum from the nodes above $t$, and those from the nodes below, alternate in sign and decrease in magnitude, and the first term of each nonempty part has the sign $(-1)^r$. An alternating sum whose terms decrease in magnitude has the sign of its first term, so each nonempty part, and hence the sum, has the sign $(-1)^r$. Hence $Q(t)>0$~\cite{berrut}, and by continuity, $\ell_j=P_j/Q$ also \mbox{at the nodes.}

\textbf{A basis.} As $P_j(\alpha_k)\neq0$ exactly when $j=k$, evaluating $\sum_{j\in[K]}y_jP_j=0$ at $\alpha_k$ gives $y_k=0$ for every $k\in[K]$. The $K$ polynomials $P_j$ of degree $K-1$ are therefore linearly independent and form a basis of the polynomials of \mbox{degree below $K$.}

\textbf{GRS and MDS properties.} As $\ell_j=P_j/Q$, every row vector $\bc\in\RR^{1\times K}$ gives $\bc\bG=(P(t_i)/Q(t_i))_{i\in[N]}$ with $P=\sum_{j\in[K]}c_jP_j$, which ranges over all polynomials of degree below $K$. Such a polynomial is determined by its values at $m\ge K$ nodes, so the rows of $\bG_{\cA}$ span the GRS code of dimension $K$ with the nodes $t_i$, $i\in\cA$, and the multipliers $1/Q(t_i)\neq0$. A nonzero polynomial of degree below $K$ has at most $K-1$ roots, so a nonzero codeword $\bc\bG$ has at most $K-1$ zero entries. Hence any $K$ columns of $\bG$ are linearly independent, and the minimum distance is at least $N-K+1$. The codeword of $P(z)=\prod_{i=0}^{K-2}(z-t_i)$ has exactly $K-1$ zero entries, so the minimum distance \mbox{equals $N-K+1$.}

\textbf{The responses.} Column $i\in[N]$ of $\bY\bG$ is $\sum_{j\in[K]}\bY_jP_j(t_i)/Q(t_i)=\bP(t_i)/Q(t_i)$, where $\bP=\sum_{j\in[K]}\bY_jP_j$ is a vector polynomial of degree below $K$. Hence~\eqref{eq:resp} gives $\bZ_i=\bP(t_i)/Q(t_i)+\bfeta_i+\bB_i$ for $i\in\cA$, and multiplying by $Q(t_i)$ \mbox{gives~\eqref{eq:grsresp}.}

\textbf{Exact affine decoding.} For affine $f$, $\bfeta=\bzero$, and $m\ge N-S\ge K+2E$. Consider the \mbox{linear system}
\begin{equation}\label{eq:bw}
\Lambda(t_i)Q(t_i)\bZ_i=\bN(t_i),\qquad i\in\cA,
\end{equation}
in the coefficients of one locator $\Lambda$ for all outputs, $\deg\Lambda\le E$, and a vector polynomial $\bN$, $\deg\bN<K+E$. By~\eqref{eq:grsresp}, $\Lambda_{\cB}=\prod_{b\in\cB}(z-t_b)$ and $\bN=\Lambda_{\cB}\bP$ solve it, as $\Lambda_{\cB}$ vanishes at the Byzantine nodes. For any solution, \eqref{eq:grsresp} gives $\bN(t_i)=\Lambda(t_i)\bP(t_i)$ at every honest node, so $\bN-\Lambda\bP$, of degree below $K+E$, vanishes at the $m-|\cB|\ge K+E$ honest responders and is zero: $\bN=\Lambda\bP$. A nonzero solution thus has $\Lambda\neq0$, and $\bP=\bN/\Lambda$ gives $\bY_j=\bP(\alpha_j)/Q(\alpha_j)$, as $P_k(\alpha_j)=0$ for $k\in[K]\setminus\{j\}$ and $Q(\alpha_j)=P_j(\alpha_j)$. Gaussian elimination thus finds a nonzero solution in polynomial time, and dividing by its locator gives \mbox{$\bP$ and $\bY$.}
\end{IEEEproof}

\section{Proof of Theorem~\ref{thm:rec}}\label{app:rec}
We first recall the error formula and expand the code in $\delta$; we then prove the bound and the rate in~(i), characterize the minimax error and its lower bounds in~(ii), and show the \mbox{cancellation in~(iii).}
\begin{IEEEproof}
\textbf{Error formula.} The error~\eqref{eq:recerr} is that of the least-squares solution of~\eqref{eq:ls}: by~\eqref{eq:reduced}, the objective of~\eqref{eq:ls} is $\|\bfeta_{\cP}-(\bY'-\bY_{\cJ_1})\bM\|_F$, and as $\bM$ has full row rank, its unique minimizer \mbox{is $\bY'=\bY_{\cJ_1}+\bfeta_{\cP}\bM^\dagger$.}

\textbf{Expansions in $\delta$.} A parity node lies within $O(\delta)$ of the node of its query, so its column of $\bG$ and its coded query are first-order perturbations of those of the query. Let $i\in\cP$ be associated with query $j$, with coefficient $c_i$, so that $t_i=\cos(\theta_j+c_i\delta h)$. As $0<\theta_j<\pi$, \mbox{a Taylor expansion gives}
\begin{equation}\label{eq:ti}
t_i=\alpha_j+\beta_i\delta+O(\delta^2),\qquad\beta_i=-c_ih\sin\theta_j\neq0.
\end{equation}
For $k\in[K]\setminus\{j\}$, multiplying the numerator and denominator of $\ell_k$ in~\eqref{eq:berrut} by $(-1)^j(z-\alpha_j)$ gives
\begin{equation*}
\ell_k(z)=\frac{(-1)^{k+j}(z-\alpha_j)/(z-\alpha_k)}{1+\sum_{a\in[K]\setminus\{j\}}(-1)^{a+j}(z-\alpha_j)/(z-\alpha_a)},
\end{equation*}
whose numerator vanishes at $\alpha_j$ and whose denominator equals one there. Hence $\ell_k(\alpha_j)=0$, and the derivative of $\ell_k$ at $\alpha_j$ is that of the numerator, $\gamma_{jk}=(-1)^{k-j}/(\alpha_j-\alpha_k)\neq0$. \mbox{With~\eqref{eq:ti}, this gives}
\begin{equation}\label{eq:gik}
G_{ki}=\ell_k(t_i)=\beta_i\gamma_{jk}\delta+O(\delta^2),\qquad k\in[K]\setminus\{j\},
\end{equation}
and $G_{ji}=1-\sum_{k\in[K]\setminus\{j\}}G_{ki}=1+O(\delta)$, as the columns of $\bG$ sum to one. Hence $\mu_i=O(\delta)$ and
\begin{equation}\label{eq:xi}
\begin{aligned}
\widetilde {\bX}_i-\bX_j&=\beta_i\delta \bv_j+O(\delta^2),\\
\textstyle\sum_{k\in[K]}G_{ki}\bY_k-\bY_j&=\beta_i\delta\bv'_j+O(\delta^2),
\end{aligned}
\end{equation}
where $\bv_j=\sum_{k\in[K]\setminus\{j\}}\gamma_{jk}(\bX_k-\bX_j)$ and $\bv'_j=\sum_{k\in[K]\setminus\{j\}}\gamma_{jk}(\bY_k-\bY_j)$ \mbox{do not depend on $i$.}

\textbf{The bound in (i).} The error is the coding mismatch amplified by $\bM^\dagger$. By~\eqref{eq:recerr}, it is at most $\|\bfeta_{\cP}\|_F\|\bM^\dagger\|_2=\|\bfeta_{\cP}\|_F/\sigma_{\min}(\bM)$. For $i\in\cP$,~\eqref{eq:eta} with $j=j_i$ gives $\|\bfeta_i\|\le2L\Delta_{\max}\mu_i$, and summing the squares over $i\in\cP$ \mbox{proves the bound.}

\textbf{The rate in (i).} Under coverage, the amplification stays bounded while the weights $\mu_i$ shrink linearly in $\delta$. By~\eqref{eq:gik}, the column of a parity worker associated with $j$ tends to the unit vector of $j$, so $\bM=\bM_0+O(\delta)$, with $\bM_0$ as in Section~\ref{sec:rec}. Under coverage, the rows of $\bM_0$ have the disjoint nonempty supports $\cP_j$, so $\bM_0\bM_0^{\tr}$ is diagonal with the entries $|\cP_j|$, and $\sigma_{\min}(\bM_0)=\min_{j\in\cJ_1}|\cP_j|^{1/2}\ge1$. Singular values are continuous, so $\sigma_{\min}(\bM)\ge1/2$ for small $\delta$. By~\eqref{eq:gik}, $\mu_i\le c\delta$ for small $\delta$, with $c>0$ independent of $f$ and $\delta$, so the bound in~(i) is at most $\kappa L\delta$ for every $\kappa\ge4c\Delta_{\max}|\cP|^{1/2}$, which includes a positive $\kappa$ even when all queries coincide \mbox{and $\Delta_{\max}=0$.}

\textbf{The minimax error in (ii).} No decoder can tell apart two models that agree on the accepted coded queries. Let $\Delta_j=\mathrm{dist}(\bX_j,\cR)$ for $j\in\cJ_1$, and let $\bphi\in\RR^C$ be a unit vector. The two models $\pm L\,\mathrm{dist}(\bx,\cR)\bphi$ are $L$-Lipschitz and vanish on $\cR$, so all accepted responses are zero under both, and every decoder returns the same estimate. Their predictions at $j\in\cJ_1$ differ by $2L\Delta_j\bphi$, so, by the triangle inequality, one of the two errors is at least $L(\sum_{j\in\cJ_1}\Delta_j^2)^{1/2}$. Conversely, returning, for each $j\in\cJ_1$, the response at a nearest coded query in $\cR$ has an error of at most $L\Delta_j$ at $j$, which \mbox{attains this bound.}

\textbf{The lower bounds in (ii).} We bound from below the distance $\Delta_j$ from a missing query $\bX_j$ to the nearest accepted coded query: by a constant for interlaced nodes, and by a multiple of $\delta$ for nearby nodes, for which only the parity queries of the cluster of $j$ come this close, while the other accepted coded queries can remain far away. Let the queries be affinely independent. The affine combination $\widetilde{\bX}_i=\sum_{k\in[K]}G_{ki}\bX_k$ equals $\bX_j$ only if $G_{ji}=1$ and $G_{ki}=0$ for every $k\in[K]\setminus\{j\}$, that is, only if $t_i=\alpha_j$, the only common root of the $P_k$, $k\in[K]\setminus\{j\}$. Interlaced nodes differ from every $\alpha_j$ and do not depend on $\delta$, so each $\Delta_j$ is a positive constant, which gives the bound $\kappa''L$. For nearby nodes and $j\in\cJ_1$, the accepted workers outside $\cP_j$ have coded queries within $O(\delta)$ of the other queries $\bX_k$, $k\in[K]\setminus\{j\}$, by~\eqref{eq:xi}, hence at a distance from $\bX_j$ that is bounded away from zero. For $i\in\cP_j$,~\eqref{eq:xi} gives $\|\widetilde{\bX}_i-\bX_j\|=|\beta_i|\delta\|\bv_j\|+O(\delta^2)$, where $\bv_j\neq\bzero$, as the $\bX_k-\bX_j$, $k\in[K]\setminus\{j\}$, are linearly independent and every $\gamma_{jk}\neq0$. Hence, for \mbox{small $\delta$,}
\begin{equation}\label{eq:Deltaj}
\Delta_j\ge\tfrac12\delta\min_{i\in\cP_j}|\beta_i|\,\|\bv_j\|,
\end{equation}
which gives the \mbox{bound $\kappa'L\delta$.}

\textbf{First-order error.} To first order, the error of a missing prediction is the average coding mismatch of its accepted parity workers. Under coverage, $\bM_0$ has full row rank, and so has $\bM$ for small $\delta$. As $\bM^\dagger=\bM^{\tr}(\bM\bM^{\tr})^{-1}$ is then smooth in $\bM$, $\bM^\dagger=\bM_0^\dagger+O(\delta)$. For $i\in\cP_j$, \eqref{eq:xi} gives $\|\widetilde{\bX}_i-\bX_j\|=O(\delta)$ and $\sum_{k\in[K]}G_{ki}\bY_k-\bY_j=O(\delta)$, so $\bfeta_i=O(\delta)$ whenever $f$ is Lipschitz near $\bX_j$, as it is under~(iii), whose Lipschitz Jacobian is bounded near the queries. Hence the error~\eqref{eq:recerr} is $\bfeta_{\cP}\bM_0^\dagger+O(\delta^2)$. As $\bM_0^\dagger=\bM_0^{\tr}(\bM_0\bM_0^{\tr})^{-1}$, column $j$ of $\bfeta_{\cP}\bM_0^\dagger$ is the average of the $\bfeta_i$, $i\in\cP_j$, so averaging these coding mismatches gives the reconstruction error \mbox{to first order:}
\begin{equation}\label{eq:firstorder}
\widehat{\bY}_j-\bY_j=\frac{1}{|\cP_j|}\sum_{i\in\cP_j}\bfeta_i+O(\delta^2),\qquad j\in\cJ_1.
\end{equation}

\textbf{The cancellation in (iii).} The first-order coding mismatch of a parity worker is proportional to its coefficient, so a symmetric pair cancels it. Let $i\in\cP_j$. By Taylor's theorem, $f(\widetilde{\bX}_i)=\bY_j+Df(\bX_j)(\widetilde{\bX}_i-\bX_j)+O(\delta^2)$, so~\eqref{eq:xi} \mbox{gives}
\begin{equation}\label{eq:etaexp}
\bfeta_i=f(\widetilde{\bX}_i)-\textstyle\sum_{k\in[K]}G_{ki}\bY_k=\beta_i\delta\bzeta_j+O(\delta^2),
\end{equation}
where $\bzeta_j=Df(\bX_j)\bv_j-\bv'_j$ does not depend on $i$. Averaging~\eqref{eq:etaexp} over $i\in\cP_j$ in~\eqref{eq:firstorder} and using~\eqref{eq:ti} \mbox{gives the error}
\begin{equation}\label{eq:errj}
\widehat{\bY}_j-\bY_j=-\delta h\sin\theta_j\,\bar c_j\bzeta_j+O(\delta^2),
\end{equation}
where $\bar c_j$ is the mean coefficient of the accepted parity workers of $j$. For the symmetric pair, the coefficients are $s_j$ and $-s_j$, so $\bar c_j=0$, which \mbox{proves~(iii).}
\end{IEEEproof}

\section{Proof of Proposition~\ref{prop:limit}}\label{app:limit}
\begin{IEEEproof}
By the triangle inequality, a coded query lies within distance less than $d_{\min}/2$ of at most one query, so, as $N<K(S+2E+1)$, some query $\bX_j$ has at most $S+2E$ such coded queries. Let $S$ workers straggle, including as many of these as possible, so that at most $2E$ of them respond, and split those into sets $\cB_+$ and $\cB_-$ of at most $E$ workers each. For a unit vector $\bphi\in\RR^C$, the models
\begin{equation*}
f_\pm(\bx)=\pm L\max\Big\{0,\frac{d_{\min}}2-\|\bx-\bX_j\|\Big\}\bphi
\end{equation*}
are $L$-Lipschitz and vanish outside the ball of radius $d_{\min}/2$ around $\bX_j$, so all other responders return zero under both. Let the workers in $\cB_+$ be Byzantine under $f_+$ and return the responses of $f_-$, and those in $\cB_-$ be Byzantine under $f_-$ and return the responses of $f_+$. The received responses then coincide, so every decoder returns the same $\widehat{\bY}_j$, whereas $f_+(\bX_j)-f_-(\bX_j)=Ld_{\min}\bphi$. By the triangle inequality, one of the two errors is \mbox{at least $Ld_{\min}/2$.}
\end{IEEEproof}

\section{Exactness of Algorithm~\ref{alg:decoder} for Affine Models}\label{app:dec}
We show that a locator with zero misfit vanishes at the Byzantine nodes and that, for systematic $\bG$, affine $f$, and $N\ge K+2E+S$, Algorithm~\ref{alg:decoder} with $e=E$ rejects every Byzantine responder \mbox{and returns $\bY$.}

\begin{IEEEproof}
For affine $f$, $\bfeta=\bzero$, and $m\ge N-S\ge K+2E$.

\textbf{Zero misfit.} Let at least $K+e$ responders be honest, and let $\blambda$ have zero misfit~\eqref{eq:misfit}, so that $\Lambda_{\blambda}(t_i)Q(t_i)\bZ_i=\bg(t_i)$, $i\in\cA$, for a vector $\bg$ of polynomials of degree below $K+e$. By~\eqref{eq:grsresp}, $\bg(t_i)=\Lambda_{\blambda}(t_i)\bP(t_i)$ at every honest node. Both $\bg$ and $\Lambda_{\blambda}\bP$ have degree below $K+e$ and agree at at least $K+e$ distinct nodes, so they are identical. At a Byzantine node $t_b$, \eqref{eq:grsresp} then gives $\Lambda_{\blambda}(t_b)Q(t_b)\bB_b=\bzero$, and as $Q(t_b)>0$ and $\bB_b\neq\bzero$, \mbox{necessarily $\Lambda_{\blambda}(t_b)=0$.}

If $E=0$, Algorithm~\ref{alg:decoder} rejects nothing, and the reconstruction below applies to exact responses. Let \mbox{$E\ge1$.}

\textbf{Exact locators.} With $e=E$, the $m-|\cB|\ge K+E$ honest responders make every locator with zero misfit vanish on the nodes of $\cB$. By~\eqref{eq:key}, as $|\cB|\le E$, the pair $(\Lambda_{\cB},\Lambda_{\cB}\bP)$ has zero misfit. Scaling both polynomials by the same constant normalizes the locator without changing the misfit. The minimum in Definition~\ref{def:loc} is thus zero, and every minimizer $\blambda_E$ gives a nonzero polynomial $\Lambda_{\blambda_E}$ of degree at most $E$ that vanishes on $\cB$, hence at no more \mbox{than $E-|\cB|$ honest responders.}

\textbf{The algebraic start and the refinement.} The responders at which $\Lambda_{\blambda_E}$ vanishes, $\cB$ included, number at most $E$ and have the smallest magnitude, zero. The $E$ responders with the smallest $|\Lambda_{\blambda_E}(t_i)|$ therefore include $\cB$, even with ties, so $\cS_1\supseteq\cB$ in line~4 of Algorithm~\ref{alg:decoder}. Rejecting $\cS_1$ leaves exact responses, so $\Psi_{\cS_1}=0$. As residuals are nonnegative, no exchange in line~9 decreases it, and line~10 replaces $\cS_1$ only by a support with a smaller residual. \mbox{Hence $\cT=\cS_1\supseteq\cB$.}

\textbf{Exact reconstruction.} The $m-E\ge K$ accepted responses are exact, so $\bY'=\bY_{\cJ_1}$ attains zero in~\eqref{eq:ls}, uniquely by the error formula of Appendix~\ref{app:rec}, and \mbox{Algorithm~\ref{alg:decoder} returns $\bY$.}

\textbf{Complexity.} Gaussian elimination finds a nonzero solution $(\blambda,\bg)$ of the linear system $\Lambda_{\blambda}(t_i)Q(t_i)\bZ_i=\bg(t_i)$, $i\in\cA$. Its $\blambda$ is nonzero, as $\bg$ would otherwise vanish at the $m\ge K+E$ responders and be zero, so, normalized, $\blambda$ is a minimizer in Definition~\ref{def:loc}. The polynomially many candidate residuals and the solution of~\eqref{eq:ls} also take \mbox{polynomial time.}
\end{IEEEproof}

\section*{Acknowledgment}
The author thanks Mahdi Soleymani, Hessam Mahdavifar, and Salman Avestimehr for initial discussions in 2022.

\bibliographystyle{IEEEtran}
\bibliography{references}
\end{document}